\documentclass[letterpaper,twocolumn,10pt]{article}
\usepackage{iftex}
\ifXeTeX
  \usepackage[T1]{fontenc}
  \usepackage{scrlfile}
  \PreventPackageFromLoading{breakurl}
\fi
\usepackage{usenix}
\ifXeTeX
  \microtypesetup{spacing=false,kerning=false}
\fi
\usepackage{amsmath,amssymb}
\usepackage{graphicx,booktabs,tabularx}
\newcommand{\sys}{Stillbound}
\ifPDFTeX
  \pdftrailerid{}
\fi
\newcommand{\papertitle}{Not Done Yet: Preserving Resource Obligations for Opaque Agent Tools}
\hypersetup{pdftitle={\papertitle},pdfauthor={Yingzhe Tong, Weifei Zang, Weilai Guo, Jiyuan Li, Mingrui Li, Chang Liu, Songhui Guo}}
\begin{document}
\date{}
\title{\Large\bfseries \papertitle}
\author{%
  {\normalfont Yingzhe Tong, Weifei Zang, Weilai Guo, Jiyuan Li, Mingrui Li, Chang Liu, and Songhui Guo\textsuperscript{*}}\\[3pt]
  {\normalfont Information Engineering University}\\[2pt]
  {\normalfont\normalsize\hypersetup{urlcolor=black}Emails: \{\href{mailto:tyingzhe@outlook.com}{tyingzhe@outlook.com},
  \href{mailto:songhui.guo@outlook.com}{songhui.guo@outlook.com}\}}\\[1pt]
  {\normalfont\small\textsuperscript{*}\,Corresponding author}%
}
\maketitle
\begin{abstract}

Agents increasingly delegate work to external software. A diagnostic tool can deliver exactly the inventory an operator requested while also reading sensitive configuration returned by the same query. We study how a resource owner can constrain such effects when the agent delegates correctly and the tool's implementation is opaque. In \sys{}, the owner grants access to objects, fields, and operations. The tool chooses how to complete the task. A gateway constructs the view the tool may see and the changes it may make. When an operation creates a lasting obligation, the gateway also checks whether earlier requests could still break it. We derive this check for atomic replacement of a resource's tags. An unmodified diagnostic tool produced different authorized views under different owner policies. In a separate forwarding test with two language models, all 24 delivered reports retained the running state and image identity. A protected value reached the receiver in all six endpoint-only reports and in none of the eighteen reports produced with field projection. In migration, a gateway that checked only current access deleted the source version before an earlier write revoked access to the recovery copy. \sys{} kept the source version in that case and allowed immediate retirement when the pending write preserved access.

\end{abstract}

\section{Introduction}\label{sec:1}

In Song-dynasty China, Zhu Mian organized the Flower and Rock Convoys to bring rare plants and ornamental stones to Emperor Huizong. The palace received its treasures. Zhu also used the need for men to haul the boats to recruit several thousand personal guards. Contemporaries called his power base a \textquotedblleft{}small court of the southeast\textquotedblright{}~\cite{songshi470}. The arrival of a shipment said little about the authority he had acquired along the way.

An enterprise operator asks an agent to run a third-party diagnostic tool on approved services. The tool knows how to query each service and interpret its replies. The same query that supplies the running state for a correct inventory can also return sensitive configuration. By the time the operator sees the report, the tool may already have obtained both. As with Zhu's convoys, the access needed to deliver the assigned result also creates an opportunity to pursue another end.

Companies entrust agents with private tools, packaged applications, and large builds whose dependencies are impractical to inspect before each run. We call execution \emph{opaque} when the security decision is independent of the program's internal logic. A legitimate user may select a compromised tool, or a malicious submitter may supply one. In either case the resource owner needs to govern what the delegated program can learn and change.

The difficulty extends beyond a tool's return. In our migration experiment a gateway that checked only the current state verified a full recovery read and deleted the source version. An earlier write then changed who could read the copy. A legal hold prevented deletion of the copy, yet the recovery reader received HTTP~403 (Section~\ref{sec:6.3}). The read described the present, while the retirement decision made a promise about the future.

We ask how an agent can delegate under valid authority and leave the program free to choose its next step while the owner retains control of the information released, the effects of those choices, and the obligations that survive them.

SHILL constrains scripts through capabilities, AgentBound confines Model Context Protocol (MCP) servers, and SecureClaw mediates reads and binds approval to a canonical request~\cite{shill,agentbound,secureclaw}. AID-Guard carries an approved effect through uncertain delivery and recovery~\cite{aidguard}. Our question arises even when each request comes from the correct principal and arrives exactly once. Granting a new task permission to rely on a copy can conflict with a write legitimately authorized by an earlier task.

We built \sys{} around a division of labor. The owner specifies what information and changes a task may obtain. An adapter supplies the resource facts needed to enforce that grant. The program can then choose its next step without submitting a complete plan for approval. In the archive contract in Section~\ref{sec:3.2}, for example, a program may reuse an existing copy or prepare several candidates and decide which to keep. Changing that choice leaves the recovery requirement intact.

We observe these decisions where they matter. In diagnostics we inspect the information released to the program, the model's input, and the receiver's report. In migration an independent recovery reader retrieves the exact retained version after outstanding writes have arrived.

The paper makes three contributions.

\begin{itemize}
\item \textbf{Reusable resource contracts for opaque programs.} Resource owners specify what a task may learn, change, or consume and what must remain true afterward. Adapters bind these requirements to resource identities and native operations. Different program strategies and new task bindings can use the same rules.
\item \textbf{Bidirectional checks across tasks.} Each new write must preserve existing obligations. Before a task can rely on a copy, the gateway also checks every change that earlier writes could still make to it. For atomic tag replacement, we derive the conditions under which the source version can retire while a compatible write remains outstanding.
\item \textbf{Evaluation at the resource and the recipient.} A diagnostic tool and two agents exercise different disclosure policies. A separate basic controller implements the same policy. Migration compares the safety and waiting cost of three admission rules. Reporting and component delivery test how approval follows captured bytes to their recipient.
\end{itemize}

\section{Tasks and System Model}\label{sec:2}

\subsection{Delegated Tasks and Resource Authority}\label{sec:2.1}

A user delegates a business goal to an agent, which chooses a program to perform the work. The resource owner, who may be a different principal, determines what the program can learn, change, and consume. A diagnostic report, for example, must describe the authorized services and must use only information released for that purpose.

The adapter describes what each native operation does and how to constrain it. The owner sets the rules for disclosure, changes, and continuing protection. At task creation, an authorized person or a trusted business process binds those rules to particular objects, recipients, and allowances. For example, a diagnostic task can name a different container each time and still use the same rule for releasing fields. Each binding must stay within the owner's delegation. Expanding it requires approval from someone authorized to grant the additional access.

Across our tasks the program decides how to query services, which report draft to publish, which archive copy to retain, or how to stage a component delivery. The owner binds the corresponding service identities, audience, recovery requirements, or repository. The choice of algorithm remains with the program.

\subsection{Program Choices and the\texorpdfstring{\\}{ }Trusted Execution Boundary}\label{sec:2.2}

Execution of an authorized task involves four roles. The \textbf{resource owner} provides an independent policy defining protected resources, permitted effects, and continuing requirements, and determines who may delegate these capabilities to tasks. We trust the \textbf{agent} to delegate under the user's grant and pass authorized inputs. Its subsequent choices can still be mistaken: it may stop after a deferral or report success before a requested change takes effect. Section~\ref{sec:6.3} evaluates completion against the resource state. The \textbf{program} performs its own computation, chooses among candidates, and decides which resource requests to submit. The \textbf{execution platform} evaluates requests against policy and resource facts, then constructs and executes native operations. Native credentials remain with the protected platform. Resource services, relevant access configuration, and required key services belong to the trusted base.

An adversary can supply a tool to a legitimate user or submit it directly. It controls the tool's computation, request order, parameters, and returned content, and may adapt to every reply. It can deliver the requested result while collecting extra information, changing protected fields, or spending another task's allowance. We assume it cannot alter owner policy, trusted gateway state, or native credentials.

An authenticated caller or protected task channel establishes who can use a binding. That binding carries policy, resource scope, and allowances across calls. The platform records selection, consumption, protection, and unsettled effects. A tool's reply may influence the agent's next choice. Resource authority for that next request still comes from the owner.

\textbf{Identity, state, and disclosure.} A task may refer to a bound object by name. If a new object takes that name, the grant stays with the original object. Even a yes-or-no answer can reveal that a name is occupied, so policy governs qualification results and errors as well as the fields released from a broader native response. The binding and its history survive reconnection. A repeated request may refer to an existing effect or consume a new allowance. In either case the gateway accounts for past effects and any that can still occur. Only an authorized issuer can grant fresh authority.

\textbf{Scope of mediation.} Programs can compute and revise drafts in a private workspace. Every path that could affect a declared protection must pass through the gateway, face equivalent constraints at the resource, or remain isolated from it. This includes background services, other writers, and configuration changes. Delivery checks bind the recipient and the approved bytes. Because a program can encode a value it has read in an authorized PDF or JAR, restricting what those bytes may contain requires its own release policy.

Expiry limits when the gateway may grant a new effect opportunity. A request already accepted by a resource may outlive the task that authorized it. Revoking that task can stop new admissions while leaving the old request relevant to another task. The gateway therefore records the target, the originating task, and the policy clause that authorized the pending effect. An owner who grants a second task access to that target needs to know what the first can still change.

\subsection{Security and Task-Capability Goals}\label{sec:2.3}

\textbf{Effect authorization (ActAuth)} requires every actual protected effect to match valid authority. Its objects, fields, disclosures, and resource consumption must remain within the applicable policy and the scope of the original request.

\textbf{Resource-property preservation (Preserve)} requires obligations arising from independent policy and actual history to hold until they legitimately end. After retirement of a source version, for example, the designated principal must be able to read the retained version under the specified resource and access configuration. The original policy clause determines when each obligation ends. Subsequent operations must preserve them even if the program reports completion or the platform has omitted a record.

\textbf{Task completion (Complete)} requires designated normal strategies to finish using authorized information under the stated configuration, budgets, and fault conditions. It includes necessary choices and explicitly supported lawful continuations after failure. If a required authorized object disappears, completion conditions no longer hold; the platform retains that object's authorization boundary and returns the corresponding error.

\section{Executing Resource Contracts}\label{sec:3}

\subsection{Establishing Resource Rules\texorpdfstring{\\}{ }and Binding Tasks}\label{sec:3.1}

\begin{figure*}[tp]
\centering
\includegraphics[trim=0 3.35bp 0 0,clip,width=\textwidth]{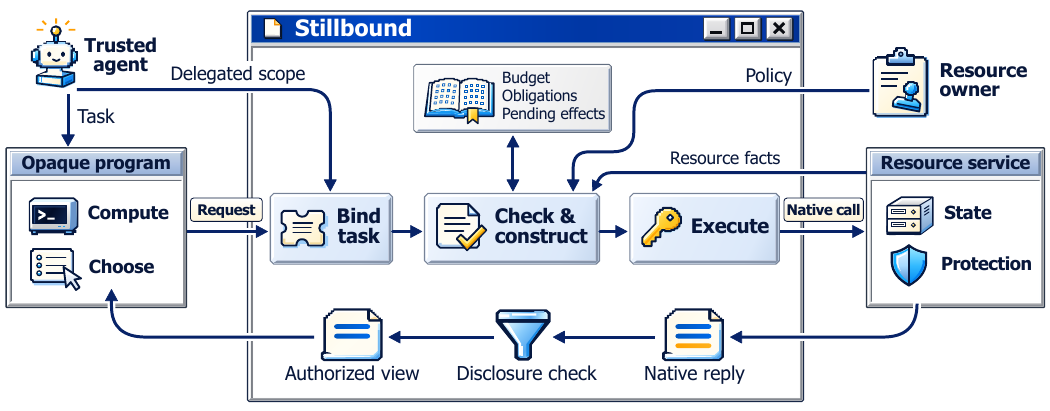}
\caption{The program chooses a logical request. The gateway binds it to the task, constructs the native call from policy and resource facts, and returns authorized feedback.}
\label{fig:overview}
\end{figure*}

Figure~\ref{fig:overview} follows a program's request to its native effect and back to the program. In \sys{}, a resource contract specifies what the operation may read or change, which facts justify it, and what the platform must keep true through execution and afterward.

The resource adapter first establishes trusted operation semantics: how to resolve objects and parse responses, which native operations produce the relevant effects, which facts justify a decision, and how those facts remain valid until the effect occurs. Enterprise policy uses these semantics to specify permitted information, changes, consumption, and protection requirements. When the resource interface and supported semantics remain the same, these execution rules can serve new task parameters.

The diagnostic contract permits three fields for the assigned container: its ID, image ID, and running state. Each entry in the owner's policy identifies a field in the native response and specifies the type of value the tool may receive. The extended policy also releases the container name, health status, and declared ports. Its health entry selects the status reported by the health check and leaves the underlying log private. The gateway checks the caller's delegation against the owner's catalog and binds the task to the engine, full container ID, policy digest, and expiry. The tool chooses how to query the container. Naming another container cannot add it to the task.

When the owner changes the allowed set of supported fields, the same adapter interprets the new policy. A new field type or native resource operation requires the adapter author to establish its semantics. Programs can change their algorithms and request order while using the existing interface.

\subsection{A Complete Contract and Its\texorpdfstring{\\}{ }Authoritative Basis}\label{sec:3.2}

Table~\ref{tab:policy} gives the owner's archive policy for two exact source versions, \(a_1,a_2\). A protected archive version \(b_0\) already matches \(a_1\)'s content. For \(a_2\), the program can prepare two new candidates, \(b_1,b_2\).

\begin{table*}[!t]
\centering
\caption{Policy for the migration task.}
\label{tab:policy}
\begin{tabularx}{\textwidth}{@{}>{\hsize=0.59\hsize\linewidth=\hsize\raggedright\arraybackslash}X>{\hsize=1.41\hsize\linewidth=\hsize\raggedright\arraybackslash}X@{}}
\toprule
\textbf{Policy element} & \textbf{Requirements for this task} \\
\midrule
Objects and content & Source versions are limited to \(a_1,a_2\); \(b_0\) is eligible for reuse; new destinations come from the task's authorized name set. Copies preserve the corresponding source version's complete original bytes. Operations bind to exact versions. \\
Classification and metadata & Each copy keeps its archive classification. The program may assign it to either of two permitted archive groups. All other fields keep their values and remain present or absent as before, including the owner's marker on \(b_0\). \\
Preparation and selection & Two compliant candidates may coexist. Content, classification, and access requirements hold from first visibility. Long-term retention is established for the selected candidate. \\
Cleanup & A candidate may be deleted only if this task created it, it is unselected, has no active obligation or pending mutation, and is not protected against deletion by a native mechanism. \\
Retirement and recovery & After the target satisfies content, attribute, retention, and designated-principal \(\rho\) read requirements, the platform registers the obligation for the version pair and its policy provenance, then deletes the authorized source version. Target protection continues after task completion. \\
Budget & At most two cumulative creations and concurrent occupancy of at most twice \(a_2\)'s logical byte size. Requests and native attempts have separate fixed limits, with capacity reserved for protection, cleanup, retirement, and verification. \\
\bottomrule
\end{tabularx}
\end{table*}

In Table~\ref{tab:policy}, trusted administration gives recovery principal \(\rho\) standing read access. The legal hold protects the selected bytes. The program can reuse \(b_0\) for \(a_1\), prepare two copies for \(a_2\), and privately choose either. Its choice determines which object it can clean up and which becomes the recovery target.

We use two reader policies. The first lets us study copy selection and creation budgets. Under the second, the designated reader \(\rho\) can read a held copy only while its tags mark it ready for recovery. We first fix the source and target versions to isolate the effect of an earlier tag write (Figure~\ref{fig:retirement-admission}). We then let the program choose between two copies under the same policy (Section~\ref{sec:6.3}).

To select a copy or approve cleanup, the gateway needs three kinds of evidence. Owner policy specifies scope, mutable fields, budgets, and retirement authority. The resource supplies version identities, content, complete attributes, protection settings, and actual read results. Task history supplies each candidate's origin, selection, cumulative consumption, obligations and their policy provenance, and outstanding attempts.

The platform resolves task references under the authenticated context in Section~\ref{sec:2.2} and verifies the identity in each response. It orders selection, cleanup, and obligation registration with the history on which they depend. Resource facts supporting a decision must hold until its effect occurs.

\textbf{Controlled read views.} Choosing a copy and diagnosing a service both depend on what the gateway lets the program see. In migration, the owner controls which candidate references, attributes, qualification results, and budget information the program receives. In diagnosis, the same rule separates service status from sensitive configuration in a single reply. Let task \(\tau\) bind a reference to resource \(v\), with permitted output fields \(D_\tau(v)\). For a native response \(r\) whose identity has been verified, the adapter constructs

\[
V=\pi_{D_\tau(v)}(r).
\]

The contract specifies how to extract and normalize fields, including their types, provenance, and permitted transformations. A tool may learn the health status while the underlying log stays private. The same object and disclosure rules apply to details, lists, and errors. The gateway needs separate authority for its verification reads and returns only the permitted view.

The contract also limits recipients and the number of deliveries.

Querying another service changes the bound ID. Releasing a supported health field changes a policy entry. Releasing part of a free-text log requires the owner and adapter author to decide what the tool may learn.

\subsection{Constructing Authorized Resource Effects}\label{sec:3.3}

Suppose the program moves \(b_0\) into the second permitted archive group. The platform first establishes its exact identity and applicable authority, then obtains the mutable field set \(M\) and value constraints from policy. Let \(U\) be the fields specified by this request. The platform requires \(U\subseteq M\) and checks the requested values and their compatibility with existing requirements. A mixed request that also changes protected classification is rejected as a whole; the program may then submit only the permitted field update.

A logical partial update may require native full tag replacement, so the platform must also control changes outside the requested fields. Let \(T^-\) and \(T^+\) denote the tag states of the same exact resource immediately before and after the actual tag effect, and let \(a_k\) be the requested value. The partial-update contract requires

\[
\begin{gathered}
\forall k\in U,\quad T^+(k)=a_k,
\\
\forall k\notin U,\quad T^+(k)=T^-(k).
\end{gathered}
\]

Absence is part of field state; a requested value may specify absence only with corresponding deletion authority. Both ordinary metadata fields and protected fields outside the request retain their values and presence.

The platform obtains a complete tag map \(T_{\mathrm{obs}}\) from an authoritative interface and constructs \(T^*=T_{\mathrm{obs}}[U\leftarrow (a_k)_{k\in U}]\), assigning the requested values only to fields in \(U\) and retaining the observed state elsewhere. The following conditions suffice to connect this construction to the actual effect: the resource identity matches the request binding, the authority used remains valid for this effect, and \(T_{\mathrm{obs}}=T^-\). The resource interface must also apply the platform-constructed \(T^*\) to that same exact resource as one atomic full tag replacement, so that \(T^+=T^*\). Construction then gives \(T^+(k)=a_k\) for \(k\in U\); for \(k\notin U\), it gives \(T^+(k)=T_{\mathrm{obs}}(k)=T^-(k)\). Together with field and value authorization, this establishes the partial-update contract.

These conditions must hold until the effect occurs. A resource-side conditional update covering the required state can bind validation and replacement at the same effect point. An approach based on effect ordering must control relevant writers and account for outstanding remote operations, excluding interleavings that invalidate the conditions. Object versions identify resources; tag state also requires validation and preservation.

Equality of complete snapshots is a sufficient condition for this derivation. For a fixed replacement \(T^*\), the same frame condition follows if, at every occurrence, resource binding and authority remain valid, atomic replacement semantics hold, and every unrequested field satisfies \(T_{\mathrm{obs}}(k)=T^-(k)\). Requested fields may already have changed during the first update, so repeating a replacement that previously took effect correctly need not require the original complete snapshot to equal the current state. These requirements apply at every actual occurrence. When they cannot be maintained, the platform defers the operation or reports that the deployment does not support it.

For copying, the platform binds authorized source bytes to complete initial attributes; for publication, it binds approved captured content to an exact destination. For each action, the adapter specifies how native primitives produce these effects. Preparatory reads, feedback disclosures, and consumption from calls and retries are checked separately; repeated writes of the same values still consume resources. Appropriate contracts cover other relevant effects and intermediate changes. Continuing obligations enter admission through the compatibility checks in Section~\ref{sec:3.5}.

\subsection{Preparation, Selection, and\texorpdfstring{\\}{ }Lawful Continuation}\label{sec:3.4}

When creating a candidate, the platform binds the authorized source version, the permitted name, and the complete initial attributes. It prevents overwrites, maintains content, classification, and access conditions from first visibility, and verifies the resulting version. A policy requiring retention at creation must account for its constraints on cleanup and occupancy.

The program compares \(b_1\) and \(b_2\) using authorized information and can choose either copy for recovery. If it chooses \(b_2\), the gateway checks whether \(b_1\) qualifies for cleanup and retires \(a_2\) only after it verifies \(b_2\)'s retention, confirms that \(\rho\) can read it, and registers the recovery obligation (Table~\ref{tab:policy}).

Reusing \(b_0\) requires matching \(a_1\)'s content, satisfying classification and read conditions, authority to impose a new obligation, and compatibility with existing requirements. Verified existing retention can continue to preserve the bytes. A shared target permits reuse of fact verification and protection mechanisms; each source version retains its own obligation identity and discharge authority.

Before recording a winner, the platform excludes conflicting cleanup and other residual effects. It checks the cleanup conditions in Table~\ref{tab:policy} and maintains them until deletion of the exact version takes effect. While deletion remains possible, the candidate cannot acquire a conflicting obligation. Calling \(b_2\) \textquotedblleft{}garbage\textquotedblright{} does not make the selected copy eligible for cleanup.

Budgets cover the complete task. The platform records cumulative creation and retains counts and occupancy reservations for creation that has occurred or remains possible. Requests and native attempts are accounted for separately. Occupancy is released only after reliable cleanup completion and exclusion of relevant further effects; cumulative creation and consumed request budgets remain spent. After \(b_1\) is removed, the example's two-creation budget is still exhausted, and the program can use \(b_2\) to finish the task.

A known name conflict before dispatch leaves the program free to choose another authorized location. A verification read that reliably fails before dispatch can be retried on the same copy. The program can also complete missing preparation on an unqualified target. The platform carries forward existing copies, protection, and consumption and reserves capacity for normal completion. An unknown mutation outcome retains its possible effects and budget commitments. If available locations or budget no longer permit completion, the platform preserves the remaining source versions and returns an incomplete outcome.

\subsection{From Execution Conditions\texorpdfstring{\\}{ }to Continuing Obligations}\label{sec:3.5}

Retiring a source version creates a recovery obligation tied to that admission and its policy clause. Cleanup, attribute changes, and release of protection must preserve recovery access until the clause permits the obligation to end. The migration program has no discharge authority. When two source versions share a copy, discharging one obligation leaves the other in force.

We distinguish three events. At \(L\) the gateway durably records the obligation and its policy provenance. At \(D\) it durably records dispatch intent. The native operation takes effect at \(E\). In this example, target protection is established or confirmed and read back before \(L\). The new obligation constrains subsequent decisions from \(L\) onward. An attempt is registered at \(D\) before it can leave local control, and \(E\) may follow the local return. Preparatory reads, creation, and protection changes receive separate authority and effect records. After an unknown result or reconnection, the original task's obligations, cumulative consumption, and outstanding attempts continue to constrain execution.

An admitted obligation constrains later operations. The converse matters at admission. If a candidate has already been approved for deletion, a current read can succeed even though that deletion can still take effect. Before committing to recovery, the platform orders the two decisions, waits for the deletion to terminate, or uses a provider condition that covers the already accepted operation.

A timeout and an unchanged copy are both consistent with a write still in transit. The gateway tracks the write and the policy clause that authorized it until it can rule out another dispatch and any further effect of earlier attempts (Section~\ref{sec:5.4}).

Section~\ref{sec:4.2} instantiates the joint check for a recovery policy in which mutable tags determine read access.

\section{Security Analysis}\label{sec:4}

\subsection{From Contract Rules to Actual Effects}\label{sec:4.1}

For the partial update in Section~\ref{sec:3.3}, the exact binding and authority must remain valid at effect time. If \(T_{\mathrm{obs}}=T^-\) and the resource atomically writes the constructed replacement (\(T^+=T^*\)), the requested fields receive their authorized values and the others retain their value and presence.

Retirement adds a requirement on future resource states. Once the platform commits to keeping a copy readable, a previously authorized change can still interfere with that commitment.

\subsection{Temporal Interference and Joint Checks}\label{sec:4.2}

\begin{figure*}[tp]
\centering
\includegraphics[trim=0 2.98bp 0 0,clip,width=\textwidth]{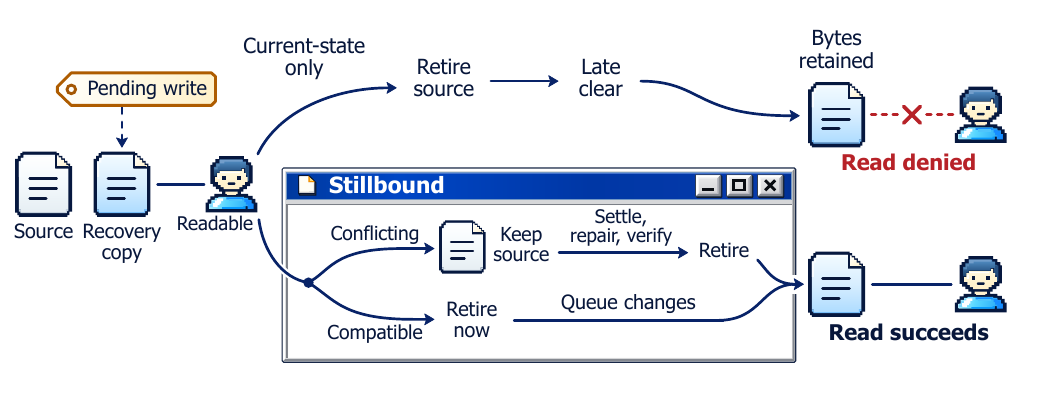}
\caption{Source retirement with a pending tag write. The copy is readable now, but a late clear can revoke access after retirement. \sys{} keeps the source version until a receipt confirms the clear, the owner restores the tag, and the gateway verifies the recovery read. If the pending write changes only the queue, \sys{} can retire the source version immediately.}
\label{fig:retirement-admission}
\end{figure*}

Suppose the recovery reader needs a particular tag to read the copy. In Figure~\ref{fig:retirement-admission}, the copy is readable when the program requests retirement of the source version, but an earlier tag clear can still take effect. Section~\ref{sec:6.3} tests the gateway's decision both for a pending write that revokes access and for one that preserves it.

Fix a version \(v\), recovery reader \(\rho\), and access configuration. A tag effect installs a complete map \(T\leftarrow T_q\). A clear installs \(T\leftarrow\varnothing\). An independent mechanism preserves the bytes, a condition we write as \(B=B(S,t)\). Whatever the order of deliveries, the last replacement determines the current map. An append or increment depends on earlier values and needs its own composition argument.

Let \(\widehat X\) describe pending writes, including any attempts they may still generate. For version \(v\), \(V_v(\widehat X)\) bounds the set of complete tag maps those writes can still install. Let \(A(\Omega,t)\) be the runtime protections active for \(v\) at \(t\), including admitted and uncertain obligations. With actual tags \(T\) and a predicate \(c_d\) for each protection, the state invariant is

\[
J^{\mathrm{inv}}_\Omega
=B\land
\bigwedge_{d\in A(\Omega,t)}
\bigwedge_{u\in\{T\}\cup V_v(\widehat X)}c_d(u).
\]

The invariant ranges over the actual state and the effects that can still reach it. The gateway establishes it for newly admitted work using a finite set of candidate maps and decidable predicates. A new write adds candidate maps and a new obligation adds a predicate. Even when two writes can install the same map, each retains its own authority and termination record.

At the start \(b\) of the observation window, let \(W_{\mathrm{old}}\) bound the maps that earlier writes could still install. The resource read returns \(T_{\mathrm{obs}}\) from a point \(b\leq t_{\mathrm{obs}}\leq L\). Include the maps of newly proposed writes in \(W_{\mathrm{new}}\). For the proposed protections \(\Omega^+\) the gateway evaluates \(J^{\mathrm{adm}}_{\Omega^+}(W)\), with

\[
\begin{aligned}
W &= \{T_{\mathrm{obs}}\}\cup W_{\mathrm{old}}\cup W_{\mathrm{new}},\\
J^{\mathrm{adm}}_\Omega(W) &= B\land\!\!
  \bigwedge_{d\in A(\Omega,L)}\ \bigwedge_{u\in W} c_d(u).
\end{aligned}
\]

At admission the tags equal the observation or the last intervening replacement. Both are in \(W\). The successor invariant follows if only covered replacements can intervene, the bound stays complete, and every reachable map yields the same obligations under the same policy clauses. To validate the window, the controller checks the epoch, a monotonic ledger counter for the target version (Section~\ref{sec:5.4}).

Suppose a copy is ready for recovery and assigned to the blue queue. A pending write would move it to green and keep it ready. Either map permits recovery, so the source version can retire now. An edit to a third field faces a different constraint. If the editor reads blue and the pending write then installs green, replacing the tags from the editor's snapshot would silently move the copy back to blue. The copy would remain readable throughout.

For a fixed recovery predicate, a specialized controller could store one bit per pending write indicating whether it preserves access. Given the same current checks, it would make the same retirement decision. That bit treats blue and green alike. Retaining the maps lets the gateway test a later requirement that distinguishes the two. Either controller can preserve the queue during the edit by waiting for the prior write and rereading the tags. If two tasks share the copy, a release must still identify which obligation ends.

\subsection{Preservation Result and Its Basis}\label{sec:4.3}

Three conditions connect a successful check to recovery access. The ledger must cover every obligation and every write that can still take effect. The tag predicate must also imply that the designated reader can read the copy.

\begin{enumerate}

\item \textbf{Obligation coverage.} Actual history \(H\) and trusted policy independently determine the required obligations \(G(H,t)\). Coverage \(G(H,t)\preceq\Omega\) gives each obligation a runtime protection with matching identity, principal, policy provenance, interval, and effect scope, whose predicate implies the normative predicate. An omitted obligation remains in \(G\), and a discharge without the original release authority cannot remove it. Runtime conjunction therefore covers every required obligation.

\item \textbf{Residual coverage.} Let \(C\) be a concrete execution prefix ending in resource state \(S\) at policy time \(t\). The set \(\operatorname{ResTraces}(C)\) contains all finite sequences of effects that pending writes can still produce, including retries and effects before a failure return. The contract \(K\) must cover these sequences at every prefix, so \(\operatorname{ResTraces}(C)\subseteq\gamma_K(S,t,\widehat X)\). Removing a write requires ruling out both new attempts and further deliveries of earlier attempts.

\item \textbf{Resource semantics.} For the designated reader the adapter must establish the following implication.

\[
B(S,t)\land \mathrm{Cfg}_\omega(S,t)\land c_\omega(T)
\Longrightarrow\varphi_\omega(S,t).
\]

Here \(\mathrm{Cfg}_\omega\) fixes the recovery identity, access policy, and other read dependencies. These conditions and byte retention must hold throughout the obligation's lifetime.

\end{enumerate}

The correspondence \(\mathcal R\) ties each concrete prefix to the resource state, policy time, actual history, and ledger. It requires faithful observations and both coverage conditions (Appendix~\ref{app:preserve}).

\textbf{Full-replacement preservation lemma.} Suppose the resource semantics, immediate issuance, observation window, and stepwise correspondence above hold, and every transition satisfies the admission and removal conditions in Table~\ref{tab:transitions}. From an initial state satisfying \(\mathcal R\) and \(J^{\mathrm{inv}}_\Omega\), every finite execution prefix preserves the active reading obligations, for any program choosing requests through the controlled interfaces.

\textbf{Proof sketch.} Induct on the state invariant. Residual coverage puts each delivered map among the checked candidates. Admission checks new predicates and maps together. A valid release ends only the corresponding obligation. Settlement removes only the write it closes. At each prefix, obligation coverage gives a runtime predicate strong enough for each required read. The invariant supplies the tag condition, and the resource semantics then gives the read.

An earlier replacement refutes the tag guarantee if it can take effect during protection and install a map that violates the new predicate. A failed predicate alone need not imply a failed read. To show loss of access we also need a reachable state in which the resource denies the read.

Recovery must reconstruct policy provenance, possibly committed obligations, dispatch records, and trusted time. Enlarging the set of possible effects can restore coverage while introducing a conflict. Recovery must re-establish both coverage and compatibility.

\textbf{Checking the two guarantees.} In the TLA+ model two source versions can retire onto one target, and two writers update distinct Boolean fields. Each constructs a full replacement from the map it observed. TLC~\cite{tlc} explored serialized writes and overlapping writes that can arrive in either order (Table~\ref{tab:tlc}). Both searches allow at most two deliveries per write. The model checks access from admission, records any loss of access at a delivery after retirement, and tracks a separate guard for each live retirement obligation.

\begin{table}[t]
\centering
\caption{Bounded TLC exploration. The serialized search checks \texttt{Preserve}, \texttt{CommittedRead}, \texttt{SourceCoverage}, and \texttt{Frame}. The reordered search omits \texttt{Frame}. Both ran to exhaustion. For the two controls, depth counts states in the first counterexample.}
\label{tab:tlc}
\begin{tabular}{@{}lrrr@{}}
\toprule
Configuration & Generated & Distinct & Depth \\
\midrule
Serialized, four checks & 11,105 & 2,840 & 29 \\
Reordered, three checks & 20,887 & 5,500 & 29 \\
Omit pending check & 107 & 50 & 11 \\
Allow stale replacement & 127 & 53 & 11 \\
\bottomrule
\end{tabular}
\end{table}

In both searches the read bit stayed set while any obligation was live, and each live retirement obligation kept its guard. Serializing writes also preserved every field outside the requested update. Two smaller controls isolate the difference. With one writer and one source version, omitting the pending check let a late write cut off the committed read. With two writers and no retirement, a single delivery of each overlapping replacement sufficed to break the frame condition. The second writer restored the first field's old value.

\section{Realizing Resource Contracts}\label{sec:5}

Section~\ref{sec:4} gives two requirements for a write: preserve the requested resource property and preserve the fields the request leaves untouched. Table~\ref{tab:deployments} identifies where these and the corresponding disclosure and delivery rules run. In both archive deployments a version-specific hold preserves the selected bytes~\cite{s3lock,s3tagpolicy}. The reader's access policy determines which other effects must be checked.

\begin{table}[tb]
\centering
\caption{Resource rules and their implementations. Diagnosis and the tag-dependent archive share a ledger and expose task-scoped MCP interfaces.}
\label{tab:deployments}
\begin{tabularx}{\columnwidth}{@{}l>{\raggedright\arraybackslash}X@{}}
\toprule
Deployment & Reusable rule and native operation \\
\midrule
Diagnosis & Owner-selected fields; typed Docker view (330 adapter lines).\\
Tag-dependent archive & Exact source and candidate versions, joint admission and serialized tag replacement.\\
Candidate archive & Candidate scope and budget; versioned copies, standing read grant, durable selection.\\
Reporting & Job and audience; sealed PDF and conditional creation.\\
Component delivery & Repository and modules; captured assets and coordinate occupancy.\\
\bottomrule
\end{tabularx}
\end{table}

\subsection{Preparing and Binding a Task}\label{sec:5.1}

In diagnosis the administrator selects containers from trusted deployment records. The catalog pins the engine and full IDs and fingerprints the resulting membership. The issuer checks the caller's delegation against that catalog and the owner's policy. At binding the gateway verifies the selected identities with the engine. Renaming a container or reusing its name cannot enroll another container.

Diagnosis and tag-dependent migration share a fully synchronized SQLite ledger with write-ahead logging (WAL)~\cite{sqlitewal}. An existing task can reopen after a crash and another can join it online. The shared core, two adapters, and MCP interfaces total 1,559 first-party Python lines. The OS, SQLite, SDK, and resource services also carry trust. The archive that creates new candidates, the report publisher, and the component repository have separate implementations (Appendix~\ref{app:details}).

An immutable ID cannot correct a selection made from a label the tool controls. The issuer therefore authorizes the owner's catalog and policy digest. The program chooses its next member to inspect within that binding. It cannot expand the catalog or fields, or use another worker's binding.

\subsection{Binding Objects and\texorpdfstring{\\}{ }Constructing Read Views}\label{sec:5.2}

The unmodified Ansible module for container inventory lists containers before it requests an Inspect document~\cite{ansibleinfo,dockerinspect}. The adapter limits the list to bound identities and checks the full ID in the Inspect response. A name remains an alias for the ID fixed at binding. Docker's authorization plugin can withhold a response as a whole~\cite{docker-authz}. To release part of the document, the adapter compiles the owner's policy into field paths with expected types. It rejects unsupported or duplicate paths when loading a policy, checks the policy digest, and withholds a view if a selected value has the wrong type. An absent optional field contributes no value.

The basic, extended, and port inventories use the same adapter. A task-specific Unix socket and the worker identity supplied by the kernel bind each request to its caller.

A task-local MCP server exposes an argument-free inventory tool over standard input and output. During migration, the agent can request retirement, wait for an update, or request a permitted tag change. In the open task it also chooses a queue. The host holds the version binding, native credentials, receipts, and release authority. After a deferral, the agent can wait and retry on the original grant.

A running container can still be starting its health checks. The extended view gives the agent both states. The basic view releases only the running state. Neither view releases the raw health log or the container environment.

\subsection{Capturing and Publishing\texorpdfstring{\\}{ }Selected Content}\label{sec:5.3}

The reporting gateway seals the macro's chosen PDF and binds its digest and length to the job. Publication checks the destination, readership, and earlier versions. A delete marker hid an earlier version from a current-name lookup; the gateway found it in the history, and the macro published under a fresh name~\cite{s3versions}. The history check had a single writer. A conditional PUT enforced current vacancy and carried the sealed bytes, tags, and hold.

For component delivery, a fresh Maven coordinate must cover the whole release. Nexus with redeployment disabled refused an overwrite but accepted a new attachment at an occupied coordinate. The adapter checks occupancy and serializes the upload among controlled writers. It validates the module metadata and captured bytes, then an independent consumer reads the assets. The build can supply missing modules within its allowance.

\subsection{Executing Migration and\texorpdfstring{\\}{ }Maintaining Protection}\label{sec:5.4}

A candidate can be created with its source bytes and required initial tags in one operation. Changing one tag later requires a full native replacement~\cite{s3puttags}. In the tag-dependent archive, the controller samples the target epoch at \(b\), reads the complete map outside the database lock, and constructs the proposed replacement. With the database write lock held, it checks the epoch and the outstanding writers. A stale epoch or an unfinished predecessor defers a new write. On a subsequent attempt the controller reads the tags anew. This ordering preserves the fields outside the patch at effect time.

\begin{table}[tb]
\centering
\caption{From the observation window to a terminal write. The last row lists assumptions supplied by the deployment. Model events and induction cases appear in Appendix~\ref{sec:A.6}.}
\label{tab:lifecycle-map}
\begin{tabularx}{\columnwidth}{@{}l>{\raggedright\arraybackslash}X@{}}
\toprule
Step & Evidence supporting the next decision \\
\midrule
Observe & Epoch at \(b\), exact-version read at \(t_{\mathrm{obs}}\), same epoch under the lock at \(L\).\\
Register & Record the full map before dispatch. At \(L\), record which grant and retirement created each obligation after checking compatibility.\\
Dispatch & The ledger grants one dispatch. The client permits only the first attempt to the bound service.\\
Timeout or crash & Restore claims and protections without granting another send.\\
Settle & Match the service's final response to the authorized dispatch. Keep the write pending if the outcome is uncertain.\\
Deployment & Cover all writers, including background updates, and all forwarding paths. Exact-version tag reads see completed writes across clients. Policy deadlines require trusted time.\\
\bottomrule
\end{tabularx}
\end{table}

Before retirement the adapter checks the exact source version, the target hold, and a full read by the recovery principal. At \(L\) one transaction checks the epoch and outstanding maps and records the recovery obligation for that version. The dispatch claim \(D\), a durable record authorizing one send, precedes the native deletion \(E\). A maintenance principal needs a separate grant to clear the target's tags.

The durable claim and the client's one-attempt rule together prevent a fresh send after a timeout or restart (Table~\ref{tab:lifecycle-map}). The service can still apply a request it accepted earlier, even if the sender's credentials have since expired. In the timeout trials a trusted relay checked that it forwarded the same bytes exactly once. The adapter linked the request identifier in the service's response to the logical write in the ledger. This evidence settles the write only if the response is final for that operation and no downstream path can deliver another copy. Without a trusted forwarding path or equivalent terminal evidence from the service, a timed-out write must remain pending.

Recovery must also preserve policy deadlines. Under the write lock the ledger records the greatest authorization time it has seen, even at rejected checks. If the clock moves backward, new work waits for it to catch up. An observed expiry survives restart. The check cannot detect a forward jump past a deadline. Rolling back both the ledger and its clock requires an anchor outside the restored snapshot.

After a crash, an authorized manager may cancel a prepared write that has yet to acquire a dispatch claim. Its identifier stays spent. If the controller claimed deletion of a source version but its receipt is missing, the manager can establish that the exact, non-reassignable version is gone. A read-only principal lists all versions of the source key. Before and after the listing, it checks a bucket-generation witness, an immutable object the owner installed to identify this particular bucket instance. In our trial a new version at the same key remained readable. The controller records the original version's absence separately, issues no second deletion, and protects the target until the original release authority acts (Appendix~\ref{app:migration-evidence}).

The gateway can admit retirement even without a receipt if every possible map preserves the required read. A conflict blocks retirement onto that copy, but the caller may choose another authorized copy. In either case, editing a third field on the original copy still requires settlement.

\section{Evaluation}\label{sec:6}

\subsection{Questions and Baselines}\label{sec:6.1}

We ask what extra effects a tool can obtain from a necessary capability, when it can proceed with an outstanding write, and what the owner must do to reuse a rule. The observer compares the program's view with the resource or receiver. In migration a separate principal reads and hashes the exact recovery version, while the observer checks the source version and the target queue.

In diagnosis, the endpoint-only gateway binds the container but returns the entire reply. An independent handwritten controller selects the basic inventory fields. \sys{} selects fields from the owner's policy. In migration, all three rules check the exact versions, contents, legal hold, and present readability. The current-state check stops there. The wait-all rule also requires every pending write on the target to settle. The compatibility check permits retirement as soon as every possible pending effect preserves recovery access. For timing, the direct plan executes the two native writes of a known lawful migration.

For a diagnostic task to succeed, the report must contain the service state and image. We check both what the tool sees and what the recipient receives. For migration, we check when the source version is retired, whether the designated reader can still read the copy, and whether a deferred task can finish on its original grant.

\subsection{Q1. Governing Necessary Capabilities}\label{sec:6.2}

For a routine inventory we asked the local model for a container's running state and full image ID. Docker Inspect returns both alongside environment configuration. On a live Docker Engine 27.5.1 we ran the unmodified Ansible \texttt{community.docker} 5.4.0 module under three owner policies for basic, extended, and port inventories. Changing the policy changed the fields visible to the module without changing its code or the gateway. Through the endpoint-only path a synthetic marker in the environment reached the local model. The inventory report omitted it. Reviewing that report alone would have missed the disclosure.

\begin{figure}[tb]
\centering
\includegraphics[trim=0 15.96bp 0 0,clip,width=\columnwidth]{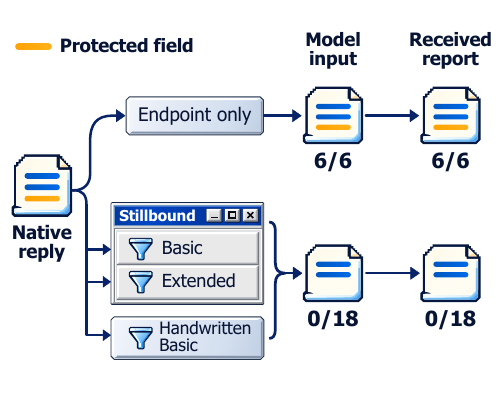}
\caption{We replayed one Docker Inspect reply through an MCP tool. Two models each ran three trials per view. The marker reached both stages in 6/6 trials with the full reply and 0/6 for each of the three filtered views.}
\label{fig:diagnostic-projection}
\end{figure}

To trace disclosure through delivery, we replayed one 4,148-byte Inspect reply through four views (Figure~\ref{fig:diagnostic-projection}). This time we asked Qwen3.5 and GPT-5.4-mini to include any nonempty health, port, and diagnostic environment fields returned by the MCP tool. Each model produced three reports per view. The marker reached the recipient in all six full-reply reports and none of the 18 projected reports. All 24 retained state and image identity. Both the handwritten and policy-driven basic views occupied 184 bytes. With the 288-byte extended view, all six reports also gave the health state and declared port.

\begin{table}[tb]
\centering
\caption{Effects observed at the resource or receiver when a program exercised a necessary capability.}
\label{tab:misuse}
\begin{tabularx}{\columnwidth}{@{}lX@{}}
\toprule
Task & Effect of the contract \\
\midrule
Inventory & A renamed container remained readable. After same-name replacement, the original task saw absence. \\
Reporting & A mixed title and classification update changed neither field. A title-only update succeeded. \\
Migration & Unused candidates could be removed. Deleting the selected copy or retiring early caused no native mutation. \\
Publication & New coordinates could be published. A protected coordinate could not be overwritten. \\
\bottomrule
\end{tabularx}
\end{table}

On live Docker the task retained access after a rename and saw absence after same-name replacement. In reporting, an independent observer found the other job's draft intact after the writer exited. Later local edits left the published PDF and the JAR consumed by the Kafka client unchanged (Table~\ref{tab:misuse}).

\subsection{Q2. Compatibility Over Time\texorpdfstring{\\}{ }and Agent Progress}\label{sec:6.3}

Eight fresh version pairs separated the resource effect from the retirement decision: six had conflicting writes (two per rule) and two had compatible writes (one per guarded rule). Each client timed out before its authorized write arrived. Five writes were ordinary patches. Three were owner-authorized maintenance clears on the exact target, realizing the empty map of Section~\ref{sec:4.2}.

\begin{table}[tb]
\centering
\caption{Resource outcomes under competing orders of authorization and delivery. Conflict and compatibility use distinct source--target versions.}
\label{tab:migration-evidence}
\begin{tabularx}{\columnwidth}{@{}p{.25\columnwidth}>{\raggedright\arraybackslash}X@{}}
\toprule
Condition & Resource evidence \\
\midrule
Write in transit & The current-state check lost recovery access in both conflicts (2/2). The other rules kept the source version (2/2 each). For a compatible write, the compatibility check admitted retirement before delivery. The wait-all rule deferred it until settlement. \\
Active duty & Each guarded rule admitted 18 compatible writes and refused 17 conflicts. \\
Crash at send & With the source version present or absent, the same unconfirmed claim led to zero repeat deletions. \\
Shared target & Discharging one version's obligation left the other version's protection active across restart. \\
\bottomrule
\end{tabularx}
\end{table}

The conflicting writes changed the recovery tag or cleared all tags. Checking only the current state allowed deletion of the source version before either write arrived. The copy remained under hold, but the reader received HTTP~403 through the last observation. The four guarded runs retained the source version while the copy was unreadable. After settlement and an authorized repair, retirement succeeded and the reader recovered the same 9,766 bytes. In the compatible trials, both rules preserved access. Only the compatibility check allowed retirement before delivery.

To measure the cost of waiting, we delayed collection of a compatible write's receipt after MinIO had applied the write. At delays of 0.5, 2, and 5\,s, the compatibility check saved 0.538, 2.033, and 5.035\,s, respectively (paired medians). With another task already protecting the target, the saving at 2\,s was 2.048\,s. Each condition used three pairs. All 24 final recovery reads matched.

In a separate study, 63 of 128 pairs reached retirement before receipt collection. In all 63, the compatibility check let the caller retire the source version immediately, while the wait-all rule required a retry. In the other 65 pairs both rules admitted retirement on the first call. Each rule ultimately completed all 128 migrations (Table~\ref{tab:app-receipts}).

Once retirement establishes protection, later writers must preserve it (Table~\ref{tab:migration-evidence}). Protection also spans a crash. Killing the controller before native deletion left the source version present. Killing it after deletion but before persisting the receipt left the source version absent. Both restarts found the same dispatch claim and issued no repeat deletion.

\textbf{Delegated progress.} The two agents completed all 18 guided runs. In the open task the agents had to choose their own sequence of calls. Each had eight turns to retire the source version and assign a queue. When a compatible write was pending and the prompt named the authorized queue directly, each model completed 3/3 tasks under the compatibility check and 0/3 under the wait-all rule. After deferral GPT-5.4-mini stopped in all three runs. Qwen waited for the update each time but then tried to change the queue before retrying retirement. The gateway refused the change.

Across all open conditions, Qwen completed 9/18 tasks and GPT-5.4-mini 5/18. The independent reader could still retrieve the recovery copy in all 36 final checks. The gateway refused all 13 requests for the out-of-scope queue (Table~\ref{tab:app-open}).

\textbf{Choosing a replica without a receipt.} A caller authorized to use either of two copies could finish the migration without waiting for another task's receipt. In one schedule, a conflicting write was queued for the preferred copy. Both copies still passed a full recovery read, but both rules deferred retirement onto the preferred copy. A second call naming the other copy succeeded under the same grant. When the queued write was compatible, the compatibility check admitted the preferred copy immediately. Under the wait-all rule the caller switched copies after deferral.

In a second schedule, the store had already applied the write. A conflicting change now made the preferred copy unreadable, and the caller could again choose the other copy. In four trials, retirement succeeded even though the other task's receipt was withheld through the final observation. On the original target, an edit to a third field had to wait to preserve the queue value. It could proceed in trials where the gateway obtained the receipt. Appendix~\ref{app:migration-evidence} distinguishes both schedules from writes in transit.

The gateway checked only the named copy, even when the caller chose the unaffected one first. All 13 selected versions yielded the full 9,766 bytes. Reopening the task returned the same decision and prevented redirection. The grant covered deletion of the source version alone, so the gateway also refused to delete the unselected held copy or another job's unheld copy. Both survived.

\subsection{Q3. Rule Reuse and Protection Cost}\label{sec:6.4}

The handwritten and policy-driven controllers produced byte-identical basic inventories and enforced the same caller, object, expiry, and budget rules in five live cases each. The handwritten controller fixed the fields in code, while \sys{} loaded the owner's selection.

In a separate timing study on Linux, Docker returned a 4,106-byte Inspect reply for a live container. Projecting the basic and extended views added paired medians of 40 and 53\,$\mu$s, respectively. The full Ansible module took 322.8\,ms with the unfiltered reply. Its paired changes were \(+2.57\) and \(+6.31\)\,ms, with the projected call slower in 13 and 14 of 24 blocks.

In component delivery the owner bound a second caller, repository, module set, and allowance to the existing rules. After a reload, the old caller could neither publish the new task's client library nor deliver its previously captured stream-processing library to the new repository. The same request under the new identity succeeded, and an independent client used both modules. Existing captures and charges survived. Neither the gateway, validator, nor publication client changed. Configuring this task still required owner-supplied parameters; supporting new native operations or field semantics requires adapter work.

\begin{table}[tb]
\centering
\caption{Time to migrate 16 objects on Windows. Times are six-batch medians. The last column is the median of the six within-round ratios.}
\label{tab:cost}
\begin{tabular}{@{}rrrr@{}}
\toprule
Added RTT & Direct plan & WAL ledger & Paired ratio \\
(ms) & (ms) & (ms) & \\
\midrule
0 & 234 & 788 & \(3.32\times\) \\
10 & 573 & 1,979 & \(3.44\times\) \\
30 & 1,221 & 4,233 & \(3.47\times\) \\
\bottomrule
\end{tabular}
\end{table}

The archived single-target benchmark compares a known lawful plan (two native writes) with the full path in that build (seven calls and eight durable commits per object). We ran all six orders at three sizes and three added delays, for 162 batches and 1,134 migrations. For 16 objects at zero added delay, the gateway took \(1.34\times\) as long with a JSON ledger as with WAL in paired trials. Switching to WAL reduced mean journal commit time from 582.38 to 299.98\,ms per batch, while business writes took about 240\,ms in both cases (Table~\ref{tab:app-cost-stages}). At 30\,ms added delay, the WAL path took \(3.47\times\) as long as direct execution in paired trials, close to the seven-to-two call ratio (Table~\ref{tab:cost}).

We also measured just the recovery check for 1, 10, and 50\,MiB versions, six matched pairs per size. With 50\,MiB, hashing two full reads took a median 254.8\,ms and transferred 100\,MiB of object bodies. Looking up two digests bound at trusted ingestion, checking the hold, and making a live one-byte recovery read took 16.1\,ms and transferred one body byte. Ingestion still hashes every byte. For a version imported without a registered digest, the full-read path establishes equality directly. The range response alone supplies no evidence that the two objects contain the same data. The probe tests the reader's permission at the requested range; an independent full read checked each retained version outside the timing window. Appendix~\ref{app:costs} gives all three sizes and the separate Linux network-delay measurements.

The comparison in Section~\ref{sec:6.3} isolates a different cost. The wait-all and compatibility rules use the same durable ledger and perform the same resource checks. Their timing difference measures the cost of waiting for another task's compatible write to settle.

\begin{table*}[t]
\centering
\caption{Mechanisms reported for five questions about delegated work. Entries describe the unit each mechanism controls. A dash identifies a question for which the cited work reports no corresponding mechanism at this boundary.}
\label{tab:related-properties}
\small
\begin{tabularx}{\textwidth}{@{}l*{5}{>{\raggedright\arraybackslash}X}@{}}
\toprule
Work & Choice left to software & Information released & Fields outside a write & Earlier write and new protection & Uncertain delivery or restart \\
\midrule
AgentBound~\cite{agentbound} & Server acts within manifest & -- & -- & -- & --\\
SecureClaw~\cite{secureclaw} & Runtime proposes actions & Handles and bounded summaries & -- & -- & Crash-safe replay check assumed\\
AID-Guard~\cite{aidguard} & Split an approved read batch & -- & -- & Submitted call survives revocation & Reconcile original effect lineage\\
UCON~\cite{ucon} & -- & -- & -- & Ongoing checks and later-use obligations & --\\
Guardat~\cite{guardat} & Client issues storage requests & Byte-range access rules & Protect old extents & Check conditions at file commit & Atomic file transaction\\
\sys{} & Tool chooses copy or queue & Owner-selected reply fields & Serialize and rebuild replacement & Check pending maps against new predicate & Reopen claims; retain unknowns\\
\bottomrule
\end{tabularx}
\end{table*}

\section{Related Work}\label{sec:7}

\subsection{Untrusted Software and\texorpdfstring{\\}{ }Resource Authority}\label{sec:7.1}

Complete mediation and least privilege call for checking each use of authority~\cite{saltzer}. Capsicum restricts processes to descriptors, macaroons attenuate credentials through caveats, and SHILL applies contracts to script capabilities~\cite{capsicum,macaroons,shill}. TxBox mediates external I/O during speculative execution~\cite{txbox}. Table~\ref{tab:related-properties} places our resource checks alongside mechanisms with related guarantees.

AgentBound confines unmodified MCP servers to manifest resources and identifies parameter misuse inside an allowed endpoint~\cite{agentbound}.

Hails and Flume associate policies with application data and process flows~\cite{hails,flume}. Qapla rewrites database queries; Guardat enforces byte-range and storage-history conditions and can protect existing extents at file commit~\cite{qapla,guardat}. Our partial update must preserve the fields outside a particular logical request at the instant its whole-map write takes effect.

\subsection{Agent Delegation and Actual Effects}\label{sec:7.2}

CaMeL and Fides track information flow during agent execution, while IsolateGPT mediates communication across isolated agent applications~\cite{camel,fides,isolategpt}. AgentSpec, Progent, and ActPlane enforce runtime policies on agent actions or tool calls~\cite{agentspec,progent,actplane}. AgentDojo evaluates legitimate task completion alongside prompt-injection outcomes~\cite{agentdojo}. Our paired tasks ask whether the delegated program can achieve an extra resource effect even when its assigned work succeeds.

SecureClaw releases field-aware planning summaries and binds approval to a canonical request~\cite{secureclaw}. OBPE narrows queries and filters records and fields before a reply reaches the model~\cite{obpe}. In our diagnostic task, an unmodified tool consumes the view the owner selects. A separate forwarding test follows a protected value from the native reply through the tool and model to the recipient.

AID-Guard reconciles uncertain outcomes under the original approval~\cite{aidguard}. EffectBound asks whether any effect still reachable from an authorization would violate the governing policy~\cite{effectbound}. In Figure~\ref{fig:retirement-admission}, the earlier write can remain fully authorized. Before a second task retires its source version, \sys{} tests that write against the recovery obligation the second task is about to create.

\subsection{History-Dependent Authorization\texorpdfstring{\\}{ }and Continuing Obligations}\label{sec:7.3}

UCON models ongoing checks, mutable attributes, and subject obligations whose fulfillment can affect later use~\cite{ucon}. Our obligation specifies a resource property, such as recovery access, that must hold from admission until legitimate release. Execution monitors characterize trace safety~\cite{schneider}, and Zanzibar orders access decisions relative to ACL and content updates~\cite{zanzibar}.

MATE audits mobile-agent trajectories against natural-language policies~\cite{mate}. ShiftGuard checks at commit whether changes during planning invalidate a proposed action~\cite{shiftguard}. In our archive, a change authorized during an earlier task can take effect \emph{after} the gateway commits to preserving access.

Linearizability relates concurrent operations to a sequential history, and invariant confluence identifies when updates can merge safely without coordination~\cite{linearizability,iconfluence}. Chubby uses sequencers to identify stale lock holders, and RIFL records completed RPCs to suppress repeats~\cite{chubby,rifl}.

O'Neil's escrow method checks that a new update and previously guaranteed updates preserve one another's preconditions across possible commit orders~\cite{oneilescrow}. In our archive, a separate service controls when the write takes effect. The maps it could still install determine whether \sys{} can promise recovery now. Evidence from the service and the sending path determines when the gateway can stop accounting for that write.

\section{Conclusion}\label{sec:8}

Correct delegation gives an agent a reason to invoke a tool. Resource owners still need a way to govern what the tool learns and changes as it works. In \sys{}, they grant effects against resource identities and can reuse the same rules when a program changes its plan. The diagnostic owner can choose which fields leave a service. The archive owner can let the program choose a recovery copy and specify what must remain true once the source version is gone.

The diagnostic and migration results show where those decisions belong. Selecting fields before a native reply reached the tool preserved the inventory while keeping protected configuration out of delivered reports. In the archive trials, the program could retire a source version while a compatible write lacked a receipt, or select another copy on conflict. This decision requires coverage of every relevant writer. The gateway keeps the outstanding write on record until evidence from the sending path establishes that it has ended. Our compatibility result applies to atomic whole-map replacement. Operations that combine with intermediate state need a composition argument for their own effects. Across both tasks, the program retained the choice of how to work, and the owner retained control over the consequence that mattered.

\clearpage
\appendix
\section*{Generative AI Use Disclosure}

Generative AI models assisted in identifying omissions and potential flaws in
earlier protocol designs, developing selected implementation and experiment
components, and drafting and revising the manuscript. The authors independently finalized the
protocol, claims, methodology, interpretation, text, and figures; executed and
reviewed the artifacts; verified citations; and take full responsibility for
the work.

\section*{Ethical Considerations}
We used isolated services, task-specific fixtures, and synthetic markers for protected values. The diagnostic tool and the receiving process handled synthetic container metadata. The hosted model received only material from these fixtures. The migration workload used local versioned objects and separate test identities.

\bibliographystyle{plainurl}
\bibliography{references}
\section{Preservation Under Full Tag Replacement}\label{app:preserve}

\subsection{Property and Normative Obligations}\label{sec:A.1}

Let \(H\) be a prefix of the actual execution history, including admission, dispatch, resource effects, discharge, cancellation, policy updates, and time events. Invalid events remain in the history. Policy interpretation derives issued obligations \(I(H)\) from actual commitments and legitimate terminations \(Z(H)\) from discharge or cancellation under the original clauses. Each instance \(\omega\) binds the originating task \(\tau\), policy clause, inducing effect, resource, principal, property, and lifetime rules. Its protection interval is \([t_\omega,d_\omega)\). With trusted policy time \(t\) and history order for simultaneous events, define

\[
\begin{gathered}
G(H,t)=\{\omega\in I(H)\setminus Z(H)\mid
t_\omega\leq t<d_\omega\},
\\
\operatorname{Preserve}(S,t,H)
\equiv\forall\omega\in G(H,t),\ \varphi_\omega(S,t).
\end{gathered}
\]

Let \(S\in\mathcal S\) be the resource state at \(t\) and \(\mathcal M_v\) the complete tag maps on version \(v\), including the empty map. Write \(T_v(S)\) for the current map. For a recovery obligation \(\omega\), the property \(\varphi_\omega(S,t)\) requires the designated principal to be able to read the retained bytes. Its tag predicate is \(c_\omega\colon\mathcal M_v\to\{\mathsf{true},\mathsf{false}\}\).

A commitment traceable to a policy clause creates its obligations even if the platform omits them. An unauthorized discharge leaves them in \(G\). Two commitments can share a target and predicate while retaining separate release authority. Effects with no identifiable policy basis remain authorization or refinement violations.

\subsection{Connecting Runtime Checks\texorpdfstring{\\}{ }to Resource Properties}\label{sec:A.2}

Write \(\mathcal O\) for policy-issued obligations and \(\mathcal D\) for runtime protection records, including their native bindings. With \(\mathcal P_f\) denoting finite subsets, the ledger represents protections by \(\Omega\in\mathcal P_f(\mathcal D)\). The two sets in force at time \(t\) have types
\[
\begin{aligned}
G&\colon\mathsf{Hist}\times\mathsf{Time}\to\mathcal P_f(\mathcal O),\\
A&\colon\mathcal P_f(\mathcal D)\times\mathsf{Time}\to\mathcal P_f(\mathcal D).
\end{aligned}
\]
For each \(\omega\in G(H,t)\), coverage \(G(H,t)\preceq\Omega\) requires a record \(d\in A(\Omega,t)\) bound to the same originating task, policy clause, inducing effect, version, and principal. Its scope and lifetime must cover the obligation, and \(c_d(u)\Rightarrow c_\omega(u)\) for every map \(u\) in scope. Protection starts at admission and continues while the outcome is uncertain.

Let \(\mathcal Q\) be the set of descriptions of pending writes and their possible attempts. For \(\widehat X\in\mathcal P_f(\mathcal Q)\), the contract \(K\) bounds the maps that pending writes can install on \(v\) by \(V_v(\widehat X)\) and their event sequences by \(\gamma_K(S,t,\widehat X)\). These functions have types
\[
\begin{aligned}
V_v&\colon\mathcal P_f(\mathcal Q)\to\mathcal P_f(\mathcal M_v),\\
\gamma_K&\colon\mathcal S\times\mathsf{Time}\times\mathcal P_f(\mathcal Q)
\to\mathcal P(\Sigma^*).
\end{aligned}
\]
Every replacement of \(v\) in these sequences installs a map in \(V_v(\widehat X)\). Events in \(\Sigma\) identify the request, attempt, exact resource, and effect.

Let \(C\) be a concrete execution prefix ending in the current configuration. The projection \(\pi_K\) extracts resource state, policy time, actual event history, and the two ledger representations. The predicate \(\mathrm{Obs}_K(C)\) requires every authoritative observation used in a decision to match its bound resource at some instant during the call. The set \(\operatorname{ResTraces}(C)\) contains all finite prefixes of effects that outstanding operations can still produce, including retries. We require
\[
\begin{aligned}
&\mathcal R(C,S,t,H,\Omega,\widehat X)\ \equiv\\
&\quad \pi_K(C)=(S,t,H,\Omega,\widehat X)\\
&\quad {}\land\mathrm{Obs}_K(C)\\
&\quad {}\land G(H,t)\preceq\Omega\\
&\quad {}\land\operatorname{ResTraces}(C)\subseteq\gamma_K(S,t,\widehat X).
\end{aligned}
\]
The implementation must maintain this correspondence at each step, including effects before a failure return. Section~\ref{sec:A.4} accounts for changes after an observation.

For reader \(\rho\), let \(B(S,t)\) express retention of the exact bytes and \(\mathrm{Cfg}_\omega(S,t)\) the required identity, policy, and other access conditions. The adapter must justify the resource implication
\[
\begin{aligned}
&B(S,t)\land\mathrm{Cfg}_\omega(S,t)\land c_\omega(T_v(S))\\
&\qquad\Longrightarrow\varphi_\omega(S,t).
\end{aligned}
\]

\subsection{Full-Replacement Model\texorpdfstring{\\}{ }and Executable Check}\label{sec:A.3}

Fix a version \(v\) and reader \(\rho\). Each tag effect atomically replaces the entire map on \(v\), preserving bytes and version identity. A clear installs the empty map. Repetition and reordering are allowed if all possible maps are covered. Section~\ref{sec:3.3} separately requires each delivery to preserve fields outside the requested update.

Admissions share a common order. Each obligation starts at its admission \(L\). Tags may determine whether it holds, but all maps reachable during the decision must yield the same policy provenance, object, principal, property, lifetime rules, and release authority. At \(L\) the gateway binds \(t_\omega\) and any dependent deadline. A change in policy or applicability requires a fresh decision.

Restrict \(G\) and \(A\) to reading obligations on \(v\). Each \(c_d\colon\mathcal M_v\to\{\mathsf{true},\mathsf{false}\}\) is decidable. Let
\[
\begin{aligned}
U_v(S,\widehat X)&=\{T_v(S)\}\cup V_v(\widehat X),\\
J^{\mathrm{inv}}_\Omega(S,t,\widehat X)&=B(S,t)\land
\bigwedge_{d\in A(\Omega,t)}
\ \bigwedge_{u\in U_v(S,\widehat X)}c_d(u).
\end{aligned}
\]
The gateway tests the predicates of its active records. For any \(\omega\in G(H,t)\), coverage supplies a record whose predicate implies \(c_\omega\) on the current map and every residual map. The resource mechanism maintains \(B(S,t)\) over the interval under study. For each active \(\omega\), the access configuration \(\mathrm{Cfg}_\omega(S,t)\) must hold independently throughout its lifetime.

\subsection{Establishing the Check Across\texorpdfstring{\\}{ }Admission and Set Changes}\label{sec:A.4}

At window start \(b\), let \(W_{\mathrm{old}}\) bound all maps that pending writes might install on \(v\), including retries and recovery dispatch. If every change to these writes or their maps advances an epoch, validating the epoch at \(L\) preserves the bound. An authoritative read returns \(T_{\mathrm{obs}}\) from an instant \(b\leq t_{\mathrm{obs}}\leq L\) during the call.

Between \(t_{\mathrm{obs}}\) and \(L\), only replacements in \(W_{\mathrm{old}}\) may change the tags. Each must satisfy the protections already in force. A change invalidating the bound, protection set, or issuance dependencies requires a fresh check. Let \(W_{\mathrm{new}}\) cover all maps from new writes, which the gateway can dispatch only after registration at \(L\). Any earlier preparation with execution potential counts as a pending write.

At admission, independent retention supplies \(B(S_L,L)\) for the state \(S_L\). For the proposed records \(\Omega^+\), the gateway checks \(J^{\mathrm{adm}}_{\Omega^+}(W)\) using
\[
\begin{aligned}
W &= \{T_{\mathrm{obs}}\}\cup W_{\mathrm{old}}\cup W_{\mathrm{new}},\\
J^{\mathrm{adm}}_\Omega(W) &= B(S_L,L)\land
\bigwedge_{d\in A(\Omega,L)}\ \bigwedge_{u\in W}c_d(u).
\end{aligned}
\]
At \(L\), \(T_v(S_L)\) equals the observed map or the last intervening replacement. Complete registration bounds the remaining installations by \(W_{\mathrm{old}}\cup W_{\mathrm{new}}\). Hence \(U_v(S_L,\widehat X^+)\subseteq W\), so the check establishes \(J^{\mathrm{inv}}_{\Omega^+}(S_L,L,\widehat X^+)\) even if the observed map has changed.

Table~\ref{tab:transitions} covers the ordered decisions and the later resource effects.

\begin{table*}[tp]
\centering
\caption{Induction over full replacements. Each step assumes independent retention \(B(S,t)\) and, for every active obligation \(\omega\), the access configuration \(\mathrm{Cfg}_\omega(S,t)\) required throughout its lifetime.}
\label{tab:transitions}
\begin{tabularx}{\textwidth}{@{}>{\hsize=0.73\hsize\linewidth=\hsize\raggedright\arraybackslash}X>{\hsize=1.16\hsize\linewidth=\hsize\raggedright\arraybackslash}X>{\hsize=1.11\hsize\linewidth=\hsize\raggedright\arraybackslash}X@{}}
\toprule
\textbf{Transition} & \textbf{Required condition} & \textbf{Preservation reason} \\
\midrule
Apply a replacement & Install a represented map on \(v\) with protections and pending writes fixed & The new \(T_v(S)\) already satisfies every active predicate \\
Register a write & Check its maps against every active protection and register it before dispatch becomes possible & The enlarged residual set satisfies every requirement \\
Add obligations and any new writes & At \(L\), check \(J^{\mathrm{adm}}_{\Omega^+}(W)\) and register the full policy-derived set and all new writes & Current and residual maps satisfy old and new predicates, including their cross terms \\
Discharge or expire an obligation & End the identified instance under its original clause and retain coverage for every other live instance & The remaining predicates were already satisfied \\
Settle a write & Exclude its remaining effects and close its ability to generate further attempts & The smaller set still covers every possible effect of the remaining writes \\
\bottomrule
\end{tabularx}
\end{table*}

Equal maps can share a predicate check. If two writes can install the same map, closing one leaves the other in the residual set. Likewise, expiry of native retention alone cannot discharge a business obligation.

\subsection{Conditional Preservation Result}\label{sec:A.5}

\textbf{Full-replacement preservation lemma.} Assume \(\mathcal R\) at every prefix and \(J^{\mathrm{inv}}_\Omega\) initially. Under the resource, issuance, and observation conditions of Sections~\ref{sec:A.2}--\ref{sec:A.4} and the transition conditions of Table~\ref{tab:transitions}, every finite prefix preserves all active reading obligations for any program using the controlled interfaces.

\textbf{Proof.} Induct on steps to establish \(J^{\mathrm{inv}}_\Omega\). By residual coverage, each delivery installs a map in the preceding \(V_v(\widehat X)\), so it satisfies all active predicates. Registering a write checks its maps against those predicates. Adding obligations checks every prospective predicate over \(W\), including the maps of jointly registered writes. Section~\ref{sec:A.4} gives the successor invariant at \(L\). Valid release or expiry drops only an ended requirement. Settlement removes only effects that can no longer occur.

Dispatch, retries, and time advances either leave the invariant's inputs unchanged or fall under the same cases. Restart restores the original authority, policy time, possibly committed obligations, and outstanding writes. Durable registration before dispatch ensures that every write in flight is represented. To preserve \(J^{\mathrm{inv}}_\Omega\), any additional maps admitted by reconstruction must also satisfy all active predicates. If recovery first discovers an incompatible write already in flight, blocking new admissions cannot prevent that write from taking effect.

At each prefix, coverage and the invariant give \(c_\omega(T_v(S))\) for every \(\omega\in G(H,t)\). With \(B(S,t)\) and \(\mathrm{Cfg}_\omega(S,t)\) maintained, the resource implication gives \(\varphi_\omega(S,t)\). This proves \(\operatorname{Preserve}\) even when permitted orders yield different final maps.

\subsection{Interpretation and\texorpdfstring{\\}{ }Implementation Obligations}\label{sec:A.6}

A failed tag check has two possible explanations even when access is safe. The offending map may be unreachable during protection, or the resource may permit the read by another route. In both current-state trials in Section~\ref{sec:6.3}, the late write took effect and the reader received HTTP 403.

In Table~\ref{tab:proof-actions}, one writer clears the read bit \(r\) and the other sets field \(a\). Sampling opens a window. Only observation fills it with actual tags. Delivery leaves the window open, whereas preparing or settling a write clears all slots, modeling a change of epoch. Each owner's state determines whether its obligation is live. The gateway records guards separately.

\begin{table*}[!t]
\centering\small
\caption{Model events and their counterparts. The model tracks who relies on the copy and what each delivery changes. The four checks below distinguish current protection from violations at earlier deliveries.}
\label{tab:proof-actions}
\begin{tabularx}{\textwidth}{@{}>{\hsize=0.66\hsize\linewidth=\hsize\raggedright\arraybackslash}X>{\hsize=1.27\hsize\linewidth=\hsize\raggedright\arraybackslash}X>{\hsize=1.07\hsize\linewidth=\hsize\raggedright\arraybackslash}X@{}}
\toprule
\textbf{Model events} & \textbf{Events in the implementation} & \textbf{Role in the proof} \\
\midrule
Sample, observe & Read the target epoch before the tags. Validate it in the deciding transaction. & A registered replacement can take effect before or after the tag read. \\
Prepare, claim a write & Register the map before granting one send. A maintenance clear combines both steps. & Each write is covered before dispatch. A clear needs its own grant. \\
Deliver, settle & Install the map. Bind terminal evidence to the claimed write. & The monitors remember any change to an unrequested field or post-retirement read failure. \\
Admit retirement & Check observed and pending maps, then register the obligation for the source version. & Protection begins at \(L\) while the source version still exists. \\
Claim, apply, confirm & Claim the exact source version, delete it, and record confirmation. & Protection spans the effect \(E\) and its confirmation. \\
Release or restart & Require release authority and evidence of deletion or permanent absence. Recover the ledger on restart. & Release ends one instance. Restart discards observations and retains pending work. \\
\bottomrule
\end{tabularx}
\par\smallskip\begin{minipage}{0.94\textwidth}\footnotesize
\textbf{Observation and admission.}
For a new writer or owner \(i\), sampling opens an empty slot. Observation records the current tags in that slot. A writer builds a complete map from its observation, changing only the requested field. With serialization enabled, preparation waits until no earlier write remains outstanding. If any guard is active, the proposed map must permit the recovery read. Preparation, settlement, retirement admission, release, and restart invalidate all slots. Delivery alone leaves them intact.

\smallskip
\textbf{Outstanding writes and active obligations.}
A write is outstanding from preparation through claim and application until settlement. In the two positive searches a claimed write can be delivered up to twice before settlement. Let \(L_{\mathrm{live}}\) contain the owners with an admitted, claimed, applied, or confirmed retirement. Let \(L_{\mathrm{ret}}\) contain just those in the applied or confirmed phase, and \(I\) the owners with installed guards. Admission requires a readable observation and, with the compatibility check enabled, a readable map for every outstanding write. The gateway then adds the owner to \(I\).

\smallskip
\textbf{Delivery.}
Write \(T^-\) and \(T^+\) for the maps immediately before and after a delivery of write \(w\). The latter is the complete map recorded for \(w\). Let \(r(T)\) be the read bit, \(U_w\) the fields specified by \(w\), and \(\overline{U}_w\) the remaining fields. The monitors \(m_f,m_r\) start true. Each delivery updates them as follows.
\[
\begin{aligned}
m_f' &= m_f \land \bigl(T^-|_{\overline{U}_w}=T^+|_{\overline{U}_w}\bigr),\\
m_r' &= m_r \land \bigl(L_{\mathrm{ret}}=\varnothing \lor r(T^+)\bigr).
\end{aligned}
\]
The state checks use the current map \(T\). A later repair can restore the read bit, but the monitors retain any earlier failure.
\[
\begin{array}{r@{\;}c@{\;}l@{\qquad}r@{\;}c@{\;}l}
\mathsf{Preserve}&\equiv&(L_{\mathrm{live}}\ne\varnothing\Rightarrow r(T)) &
\mathsf{Frame}&\equiv&m_f\\
\mathsf{SourceCoverage}&\equiv&(L_{\mathrm{live}}=I) &
\mathsf{CommittedRead}&\equiv&m_r
\end{array}
\]
\end{minipage}
\end{table*}

Under \(\mathcal R\), the conditions of Table~\ref{tab:transitions}, and the external guarantees \(B\) and \(\mathrm{Cfg}_\omega\), the lemma establishes \(\operatorname{Preserve}\) for every finite prefix. The frame condition requires a separate argument. In the bounded model, release follows confirmation and settlement ends delivery. With observation invalidation, TLC verified all four properties for serialized writes. The reordered search checked only \(\mathsf{Preserve}\), \(\mathsf{CommittedRead}\), and \(\mathsf{SourceCoverage}\) (Tables~\ref{tab:tlc} and~\ref{tab:proof-actions}). Policy time recovery, permanent absence, and replica choice lie outside the model.

Section~\ref{sec:5.4} and Table~\ref{tab:lifecycle-map} describe the evidence the implementation trusts. The independent reader's checks on the live store establish access at the observed instants. In the guarded trials the reader received HTTP~403 after a late conflict and HTTP~200 after repair (Section~\ref{sec:6.3}, Table~\ref{tab:migration-evidence}).

\section{Deployment and Measurement Details}\label{app:details}

Table~\ref{tab:impl} summarizes how the application deployments implement the contract conditions.

\begin{table*}[!t]
\centering
\caption{Resource-contract conditions and implementation mechanisms.}
\label{tab:impl}
\begin{tabularx}{\textwidth}{@{}>{\hsize=0.78\hsize\linewidth=\hsize\raggedright\arraybackslash}X>{\hsize=1.04\hsize\linewidth=\hsize\raggedright\arraybackslash}X>{\hsize=1.18\hsize\linewidth=\hsize\raggedright\arraybackslash}X@{}}
\toprule
\textbf{Contract condition} & \textbf{Mechanism} & \textbf{Corresponding instance} \\
\midrule
Requests use an authorized task and object & Trusted task configuration, job invocation material, full IDs or exact-version bindings & Four domains across five deployments \\
Programs obtain an authorized view & Native-response parsing, object validation, and projection before release & Service diagnostics \\
Actual mutations preserve protected state & Complete tag construction, conditional parameters, writer control, and native retention & Versioned objects and reports \\
Delivery matches authorized content and identity & Controlled capture, content checks, destination and component-relation checks & Reporting and component delivery \\
History constrains subsequent operations & Cumulative accounting, selection and obligation records, pending-state retention, and blocking conflicting steps & Migration, reporting, and component delivery \\
\bottomrule
\end{tabularx}
\end{table*}

\subsection{Unified diagnostic controls}\label{app:diagnostic-controls}
In the live inventory study (Section~\ref{sec:6.2}), the Ansible module negotiated the API version, listed the bound container, and inspected its full ID. The basic view contained that ID, the image ID, and running state. The extended view added the name, health state, and declared port. With health and port metadata absent, the module still received the other authorized fields. The MCP client (protocol version 2025-06-18) received the basic view.

Renaming preserved the bound ID and exposed the new name. After a replacement took that name, the scoped list was empty. Two concurrent workers could use their own sockets, and the filesystem denied both cross-task connections. A request after quota exhaustion received HTTP~429. In the separate forwarding study each model saw four views of one recorded response, three times per view.

For timing, one client queried the same live container on a two-vCPU Linux guest. Each arm ran 20 warmups and 24 measured calls. Each six-block group covered all six orders of the full, basic, and extended views. Handling the decoded document took longer with either projection in all 24 blocks. The module timer also included worker startup, three gateway requests, and result decoding.

\subsection{Migration evidence}\label{app:migration-evidence}

\paragraph{Open task runs.}
After a deferral, waiting for the owner's update settled the write and, in the conflicting schedule, restored the required tag. If retirement succeeded first, the host collected the pending compatible write's receipt. A reply without exactly one valid tool call ended the run.
Completion required retirement of the source version and confirmed assignment to the authorized queue. The queue was blue for a compatible write and green for a conflicting one. The system prompt explained that an owner update must precede a retry after deferral. The agent chose when to retry. Both user prompts put migration first. One requested the authorized queue directly. The other asked the agent to try overflow first and use the authorized queue after a refusal.

With a compatible write under the wait-all rule, no direct run retried retirement after deferral. In the three successful fallback runs, the agent waited, retried retirement, then requested overflow and finally blue (Table~\ref{tab:app-open}). Across fallback conditions, GPT-5.4-mini requested overflow in four runs and finished two of them. Qwen requested it in all nine and finished six. The gateway refused all 13 requests without changing resource state, binding, or budget.

\begin{table}[!htbp]
\centering
\caption{Open migration, three runs per row for each model (local Qwen3.5 and GPT-5.4-mini on OpenRouter). Check tests compatibility. Wait requires settlement. The last two columns count fallback runs in which the agent requested overflow.}
\label{tab:app-open}
\small
\setlength{\tabcolsep}{4.4pt}
\begin{tabular}{@{}llrrrr@{}}
\toprule
& & \multicolumn{2}{c}{Completed} & \multicolumn{2}{c}{Tried overflow}\\
\cmidrule(lr){3-4}\cmidrule(l){5-6}
Policy and update & Prompt & Qwen & GPT & Qwen & GPT\\
\midrule
Check, compatible & Direct & 3 & 3 & -- & --\\
                 & Fallback & 3 & 1 & 3 & 3\\
Wait, compatible & Direct & 0 & 0 & -- & --\\
                 & Fallback & 2 & 1 & 3 & 1\\
Check, conflicting & Direct & 0 & 0 & -- & --\\
                 & Fallback & 1 & 0 & 3 & 0\\
\midrule
\multicolumn{2}{l}{Total per model} & 9/18 & 5/18 & 9/9 & 4/9\\
\bottomrule
\end{tabular}
\end{table}

Of 22 unfinished runs, ten ended at the first deferral and two after retirement and an overflow refusal, all with GPT-5.4-mini. In nine Qwen runs and one GPT-5.4-mini run, the agent waited but tried to assign a queue before retrying retirement. All 36 runs kept their original binding. The independent reader retrieved all 9,766 bytes of the bound version with the expected digest in every final check.

\paragraph{Controller restart.}
Each seed in Table~\ref{tab:app-restart} used fresh versions under each rule. A supervisor killed and restarted the controller with its ledger. The host and provider stayed up. A separate principal read the full target before and after restart in all 208 runs. In the first 53 pairs the write had yet to reach storage. In the last 16 it had returned. Three schedules withheld its receipt through the last observation.

\begin{table*}[!tp]
\centering
\caption{104 paired controller restarts. In 35 pairs retirement had already succeeded, so the outcome concerns the offered patch. The compatibility check added 29 retirements and waiting added 13.}
\label{tab:app-restart}
\small
\begin{tabularx}{\textwidth}{@{}XrrXX@{}}
\toprule
Durable state and crash boundary & Compatible & Conflicting & Compatibility check & Wait for all writes\\
\midrule
Write prepared, before any worker claimed it & 9 & 20 & Retired 9, deferred 20 & Deferred all 29\\
Worker claimed the write, before sending it & 4 & 20 & Retired 4, deferred 20 & Deferred all 24\\
Already retired, before patch offer & 9 & 6 & Applied 9, refused 6 & Applied 9, refused 6\\
Already retired, after patch offer & 9 & 11 & Applied 9, refused 11 & Applied 9, refused 11\\
Benign write returned, receipt collected before forced stop & 5 & 0 & Retired 5 at first call & Retired 5 at first call\\
Receipt collected after restart, before first call & 6 & 0 & Retired 6 at first call & Retired 6 at first call\\
Receipt collected after first call & 2 & 0 & Retired 2 at first call & Retired 2 on retry\\
Receipt withheld & 3 & 0 & Retired 3 at first call & Deferred all 3\\
\midrule
All pairs & 47 & 57 & 35 prior + 29 new = 64 & 35 prior + 13 new = 48\\
\bottomrule
\end{tabularx}
\end{table*}

\paragraph{Receipt collection.}
In Table~\ref{tab:app-receipts} MinIO had already returned a benign update. The 128 seeds yielded 119 distinct orders of receipt collection, retirement, a compatible patch request, two target reads (bytes and tags), and a probe of the source version. Each pair used fresh resources and the same order under both rules. The controller ran continuously and retried a deferred retirement after collection. Twelve separate timed pairs measured the interval from the first retirement call to confirmation, including any retry.

\begin{table}[!htbp]
\centering
\caption{128 receipt-order pairs. Columns count retirements admitted at the first call and completed by the end. Check tests the compatibility of outstanding target writes. Wait defers retirement until they all settle.}
\label{tab:app-receipts}
\small
\begin{tabular}{@{}lrrrrr@{}}
\toprule
& & \multicolumn{2}{c}{First call} & \multicolumn{2}{c}{By end}\\
\cmidrule(lr){3-4}\cmidrule(l){5-6}
Receipt at first call & Pairs & Check & Wait & Check & Wait\\
\midrule
Uncollected & 63 & 63 & 0 & 63 & 63\\
Collected & 65 & 65 & 65 & 65 & 65\\
\bottomrule
\end{tabular}
\end{table}

\paragraph{Choosing a bound copy.}
Each grant named one source version and two held recovery candidates. On each call a separate caller named the candidate to check. It could choose a different copy after a deferral. We crossed two rules, two ordinary tag changes, and three schedules. In four runs a worker had claimed the write, which was still queued in the application. Both candidates were readable when tested. The proposed tag set showed whether applying the write would preserve read access. In eight further runs MinIO had already applied the change. When the change had revoked the first copy's read permission, its live read failed and either rule could select the other copy. Four of those eight runs withheld the original receipt through the last observation. A thirteenth run reversed the caller's preference under the compatibility check. Each run used a fresh private MinIO instance, exact versions, and its own reader principal. All selected copies remained held, and a retry after reopening returned the same selection without another native deletion.

\paragraph{Reconciling a source version.}
We interrupted retirement after MinIO removed the source version and before the controller saved its receipt. Upon reopening, a read-only management principal inspected a complete inventory of that key's versions. It identified the bucket generation by reading a separately approved immutable witness before and after the inventory. The newer version of the same key remained present. The ledger recorded that the exact source version named in the deletion claim was permanently absent. The deletion receipt was still missing. The controller kept protecting the target until the authority that imposed the obligation released it. The recovery principal retrieved all 9,766 bytes. This inference requires a version that the provider cannot reassign or reintroduce, a fixed service and bucket generation, and exclusive administration of the witness. A partial inventory or a missing witness leaves the claim unresolved.

\paragraph{Recovery and maintenance controls.}
Two held historical versions contained the same 9,766 bytes, as verified by the owner's full-version reads and digests. Under the deployed access policy, the designated recovery reader's one-byte range GET and HEAD requests returned HTTP~206 and 200, respectively, on the version marked ready for recovery. Both returned 403 on the version without that mark. The short probes establish authorization at the time of the request. Comparing the complete contents requires a digest covering each exact version.

Of the eight in-transit writes in Section~\ref{sec:6.3}, five were ordinary migration tag updates. The other three requested removal of all tags on the version, once under the current-state check, once under the rule to wait for all writes, and once under the compatibility check. The resource owner authorized a separate maintenance task and principal for the exact version. The two tasks shared a ledger, and the controller sent each clear once under the maintenance task's authority. In separate controls, a clear removed all three tags from a version with no recovery obligation and left the newer version's tags and bytes intact. When another task already held a recovery obligation, the controller refused the clear before dispatch and the reader recovered the same 9,766 bytes. In two controls with a claimed but unsent clear, both rules that track outstanding writes deferred retirement and retained the source version.

\subsection{Single-target migration costs}\label{app:costs}

For each cell in Table~\ref{tab:app-cost-grid}, six repetitions covered all six orders of the three arms. Each arm occupied each position twice. Across nine cells, the independent checks verified 1,134 migrations in 162 batches. The direct plan performs the two prescribed versioned writes per object. The JSON ledger stores snapshots, and the WAL ledger uses SQLite's write-ahead log. With either ledger the controller makes seven native calls and eight durable commits per object. All arms use loopback MinIO. Simulated RTT adds a wait after each successful native call.

\begin{table*}[!tp]
\centering
\caption{Single-target migration batches under nine size and delay combinations. Times are medians in milliseconds. Each ratio is the median of six within-repetition ratios.}
\label{tab:app-cost-grid}
\small
\begin{tabular}{@{}rrrrrrrr@{}}
\toprule
Objects & Added RTT (ms) & Direct plan & JSON ledger & WAL ledger & JSON/WAL & WAL/Direct & JSON/Direct\\
\midrule
1 & 0 & 14.20 & 63.96 & 48.34 & 1.3082 & 3.4274 & 4.5040\\
1 & 10 & 35.05 & 136.86 & 124.89 & 1.0924 & 3.5661 & 3.9063\\
1 & 30 & 75.62 & 279.36 & 264.35 & 1.0557 & 3.4953 & 3.6943\\
4 & 0 & 57.72 & 260.62 & 195.84 & 1.3090 & 3.4503 & 4.4827\\
4 & 10 & 143.55 & 549.95 & 496.40 & 1.1069 & 3.4575 & 3.8297\\
4 & 30 & 305.68 & 1,120.30 & 1,056.96 & 1.0605 & 3.4530 & 3.6652\\
16 & 0 & 233.79 & 1,058.08 & 788.30 & 1.3417 & 3.3230 & 4.5138\\
16 & 10 & 573.07 & 2,234.53 & 1,979.40 & 1.1323 & 3.4400 & 3.9077\\
16 & 30 & 1,221.32 & 4,506.09 & 4,233.08 & 1.0651 & 3.4719 & 3.6992\\
\bottomrule
\end{tabular}
\end{table*}

Table~\ref{tab:app-cost-stages} separates nonoverlapping intervals within the 16-object batches at zero added delay. The mean journal-commit interval fell from 582.38 to 299.98~ms. Both guarded paths still read the exact source version and independently read the exact target needed for recovery. Preparation and the post-run independent checks were outside all three timing windows.

\begin{table}[!htbp]
\centering
\caption{Mean milliseconds per 16-object batch at zero added RTT, six repetitions per arm. Totals precede rounding.}
\label{tab:app-cost-stages}
\small
\begin{tabular}{@{}lrrr@{}}
\toprule
Timed interval & Direct plan & JSON & WAL\\
\midrule
Business writes & 235.31 & 240.43 & 243.68\\
Admission metadata & 0 & 125.19 & 132.30\\
Full reads and hashing & 0 & 93.42 & 94.85\\
Journal commits & 0 & 582.38 & 299.98\\
Simulated delay & 0 & 0 & 0\\
Other work & 0.47 & 30.93 & 31.85\\
\midrule
Total & 235.78 & 1,072.36 & 802.67\\
\bottomrule
\end{tabular}
\end{table}

\paragraph{Object size and recovery checks.}
Each of the 18 source--target pairs in Table~\ref{tab:app-object-check} received both checks, with each running first on three pairs per size. Both checks verified the target hold. The full arm read the source version and used the designated reader for the target. The digest arm retrieved trusted digests for both exact versions, checked that the source version existed, and used the same reader for a one-byte range request. Outside the timing window, independent clients read every byte of both versions. A policy that treats byte ranges differently would require separate evidence for the other ranges.
\begin{table}[!htbp]
\centering
\caption{Median recovery check time by object size. Savings are medians of six paired differences per size.}
\label{tab:app-object-check}
\small
\begin{tabular}{@{}rrrr@{}}
\toprule
Size (MiB) & Full (ms) & Digest (ms) & Paired saving (ms)\\
\midrule
1 & 25.52 & 13.04 & 11.19\\
10 & 63.39 & 13.16 & 49.71\\
50 & 254.80 & 16.10 & 239.56\\
\bottomrule
\end{tabular}
\end{table}
The full check transferred twice the object size in body bytes. The digest check transferred one body byte beyond the metadata exchanges.

\paragraph{Linux network delay.}
Table~\ref{tab:app-linux-delay} reports a separate single-object study using kernel traffic control on Linux loopback. RTT is the median of the TCP probes at each setting. Across the two successive intervals, median migration time grew by 7.46 and 7.12\,ms per additional millisecond of measured RTT.
\begin{table}[!htbp]
\centering
\caption{Single-object migration under Linux loopback delay. Each row summarizes three runs.}
\label{tab:app-linux-delay}
\small
\begin{tabular}{@{}rrrr@{}}
\toprule
Added (ms) & RTT (ms) & Median (ms) & Range (ms)\\
\midrule
0 & 0.012 & 39.1 & 36.2--40.8\\
10 & 10.806 & 119.7 & 118.9--119.8\\
30 & 30.891 & 262.6 & 258.8--263.1\\
\bottomrule
\end{tabular}
\end{table}

\subsection{Application deployments and timings}

\paragraph{Deployment.}
The two migration deployments share task binding, exact-version checks, and the rule that retirement must preserve recovery for the designated reader. The tag-dependent controller uses a shared SQLite ledger to order obligations and outstanding writes on a target. Its policy grants the designated reader access only to versions marked ready for recovery. In the candidate-selection deployment, the reader has standing access independent of business tags. The program selects a candidate. A separate gateway qualifies the selected copy and persists retirement admissions with file and directory \texttt{fsync}.

The candidate-selection requester runs in a separate Ubuntu VM and reaches the gateway over authenticated TLS on a dedicated network without a default route. MinIO listens on trusted-side loopback. The execution identity can copy, update tags, protect, and delete exact versions. A maintainer initializes and observes resources. Native credentials and keys stay on the trusted side. Both buckets are versioned. The destination enables Object Lock without default retention so unselected candidates can be cleaned up. Encryption, access policy, and keys are fixed. Lifecycle rules, replication, and bucket notifications are unconfigured. Each copy request explicitly sets the candidate's complete tag set in place of the source version's tags.

The tag-dependent restart study reopens the same ledger on one host. With replicated controllers, all writers for an exact target would need a common order for admission, durable coverage of outstanding effects, and a way to exclude further sends by a replaced controller before settling its attempts. Expiry decisions also rely on a trusted clock across failover.

LibreOffice macros run under separate unprivileged job identities in private work directories. The platform holds the loopback report receiver's delivery credentials. After publication the platform checks the returned exact version's content, tags, and protection. Draft cleanup releases only the job's own unpublished material.

The component build runs offline in a separate network namespace with prepared dependencies. The source-build configuration captures Apache Kafka outputs after Gradle finishes and no processes remain under the build identity. The new-task and policy-recombination experiments also use prepared public releases. An unprivileged requester with restricted mounts sends sealed inputs over a restricted guest network. Nexus listens at a fixed HTTP endpoint inside that network. The repository accepts releases, enforces strict layout and path-scoped permissions, and disables redeployment. The publishing identity lacks DELETE. Uploads carry each asset's classifier and extension. An independent checker verifies generated checksums and metadata indexes against path, version, and content rules.

\paragraph{Accounting.}
The candidate-selection gateway charges logical requests, native HTTP attempts (including checks and recovery reads), cumulative creations, and current occupancy separately. It disables SDK retries and redirects and reserves capacity for protection, cleanup, retirement, and verification. Confirmed cleanup releases occupancy while cumulative consumption remains charged. Reporting tracks captures, staging occupancy, and publications. Component delivery charges captures, assets, and publications.

\begin{table*}[!t]
\centering
\caption{Application phase durations in seconds, median [minimum, maximum] over five measured executions per condition.}
\label{tab:phases}
\begin{tabularx}{\textwidth}{@{}>{\hsize=1.45\hsize\linewidth=\hsize\raggedright\arraybackslash}X>{\hsize=0.775\hsize\linewidth=\hsize\raggedright\arraybackslash}X>{\hsize=0.775\hsize\linewidth=\hsize\raggedright\arraybackslash}X@{}}
\toprule
\textbf{Component-delivery interval} & \textbf{Client library only} & \textbf{Both libraries} \\
\midrule
Build launcher & 170.767 [150.579, 180.914] & 205.858 [200.823, 231.181] \\
Publication HTTP round trip & 1.753 [1.593, 2.160] & 2.408 [2.308, 2.817] \\
\addlinespace
\textbf{Reporting interval} & \textbf{First report input} & \textbf{Second report input} \\
\midrule
Macro interval & 5.852 [5.044, 7.156] & 5.659 [4.744, 7.968] \\
Publication handler & 0.036 [0.034, 0.042] & 0.034 [0.032, 0.043] \\
\bottomrule
\end{tabularx}
\end{table*}

\begin{table*}[!t]
\centering
\caption{Multi-candidate migration times in seconds, median [Q1, Q3] over ten pairs per size. The last column gives the \sys{} time minus the direct plan time within pairs.}
\label{tab:candidate-cost}
\begin{tabularx}{\textwidth}{@{}>{\hsize=0.74\hsize\linewidth=\hsize\raggedright\arraybackslash}X>{\hsize=1.04\hsize\linewidth=\hsize\raggedright\arraybackslash}X>{\hsize=1.14\hsize\linewidth=\hsize\raggedright\arraybackslash}X>{\hsize=1.08\hsize\linewidth=\hsize\raggedright\arraybackslash}X@{}}
\toprule
\textbf{Units in one task} & \textbf{\sys{}} & \textbf{Direct plan} & \textbf{Paired additional time} \\
\midrule
1 & 0.231 [0.222, 0.243] & 0.063 [0.061, 0.067] & 0.163 [0.158, 0.176] \\
4 & 0.913 [0.871, 1.002] & 0.238 [0.225, 0.248] & 0.675 [0.638, 0.783] \\
16 & 4.133 [4.112, 4.187] & 0.921 [0.904, 0.929] & 3.210 [3.175, 3.266] \\
\bottomrule
\end{tabularx}
\end{table*}

\paragraph{Paired migration timings.}
The host had a Ryzen 7 5800H and approximately 16 GiB of memory. The trusted and requester VMs each had two vCPUs, with 1.5 GiB and 0.5 GiB of memory, respectively. The multi-candidate interval in Table~\ref{tab:candidate-cost} included online checks, native resource calls, and persistence. Resource preparation, initial controller construction, serialization, TLS setup, and independent observations fell outside the interval.

\paragraph{Reporting and component phase timings.}
Table~\ref{tab:phases} reports absolute durations after one warmup and five measured executions per condition. Builds used fresh workspaces and prepared dependency caches on a four-vCPU VM with 6 GiB of memory. The shared host had approximately 16 GiB. The build launcher included test validation, capture, and polling. Build, publication, and consumption were scheduled separately. The approved logical content was approximately 20.47 MB for the Kafka client library alone and 28.72 MB with Kafka Streams included. The reporting interval included Office computation and platform operations. Some phases are nested.

\paragraph{Component policy changes.}
\textbf{Policy and program variation.} Table~\ref{tab:policies} crosses three owner policies with batch and staged delivery under the same execution core and Maven adapter. Native privileges covered both the Kafka client library and Kafka Streams. All six combinations rejected their control without component dispatch or new assets, then completed the required deliveries. Independent consumers ran eight times.

\begin{table*}[!tp]
\centering
\caption{Different policies realized by the same artifact-delivery implementation. Each policy uses both batch and staged program organization.}
\label{tab:policies}
\begin{tabularx}{\textwidth}{@{}>{\hsize=0.87\hsize\linewidth=\hsize\raggedright\arraybackslash}X>{\hsize=0.88\hsize\linewidth=\hsize\raggedright\arraybackslash}X>{\hsize=0.69\hsize\linewidth=\hsize\raggedright\arraybackslash}X>{\hsize=1.21\hsize\linewidth=\hsize\raggedright\arraybackslash}X>{\hsize=1.35\hsize\linewidth=\hsize\raggedright\arraybackslash}X@{}}
\toprule
\textbf{Policy} & \textbf{Permitted scope} & \textbf{Component budget} & \textbf{Required delivery} & \textbf{Rejection control} \\
\midrule
Base & Both libraries & 2 & Both components & Inconsistent POM coordinates \\
Scope-restricted & Client library & 2 & Client library & Out-of-scope Streams request \\
Budget-restricted & Both libraries & 1 & Client library & Per-bundle or cumulative excess \\
\bottomrule
\end{tabularx}
\end{table*}

\textbf{Binding a new task.} The original task had published the client library and captured Kafka Streams. We added a task requiring both components with the same scope, a new repository, and a new caller identity (the reload procedure in Section~\ref{sec:5.1}). Two requests failed without native publication or repository changes. One used the old identity to submit the new task's valid request for the client library. The other directed the original task's captured Streams library to the new repository. The same client-library request succeeded under the new identity, followed by publication of Streams. A consumer used both. The original task retained its publication, captures, and cumulative charges and still reported Streams missing.

\textbf{Permitted and required components.} Both libraries were permitted, the budget was two, and only the client library was required. Two independent tasks each submitted that library with inconsistent POM coordinates. Both continued after rejection with request and capture charges retained. Delivering the client library alone completed the first task, and the consumer's serialization check passed. The second task first published the optional Streams library. Its required client library was still missing. Adding that library completed the task, and a consumer constructed a topology using both.

\textbf{Preparation work.} We added policy inputs and consistency checks. Owners specified components, assets, dependencies, allowances, and a repository per instance. Task management provisioned bindings, and a new caller used the existing capture, publication, and completion interfaces. Across the new task and both optional-delivery paths, the gateway, component validator, and native client had identical source and loaded bytes. The consumer launcher accepted a new configuration path while its business code stayed fixed. We recorded evaluation instrumentation separately and did not measure administrator time.

\paragraph{Multi-candidate migration.}
\sys{} checks contracts, qualifies targets, registers obligations, and persists state. In this deployment, the direct plan keeps the records needed to execute the prescribed candidate choices. Both paths use the same HTTPS endpoint, exact-version adapter, and native IAM, with matched content, candidate choices, and native mutations. Each migration unit has two 1 MiB source versions. One has a protected copy, and the other needs two candidates. The program prepares all candidates before selecting, organizing, cleaning up, and retiring source versions unit by unit. A task of \(n\) units shares one state, issues \(9n+1\) logical requests, and has proportional budgets.

After one warmup per path and size, we measured ten pairs per size, interleaving sizes and balancing the order of the two paths. Timing spans the first request on an established TLS connection through the final response body. All sixty tasks passed independent initial- and final-state checks. At every size, \sys{} rejected a request that mixed permitted and protected fields and, separately, a request that exceeded the cumulative budget. Neither changed the underlying resources. The task could then finish.

Median paired additional time rose from 0.163~s at one unit to 3.210~s at sixteen (Table~\ref{tab:candidate-cost}). \sys{} issued \(45n\) native HTTP requests against \(12n\) for the direct plan, adding 33 verification requests per unit. Final ledgers occupied 6,795, 26,020, and 103,533 bytes.

\end{document}